\documentclass[11pt,a4paper]{article}
\pdfoutput=1

\usepackage[normalem]{ulem}
\usepackage{xcolor}

\usepackage{jheppub}

\usepackage[utf8]{inputenc}
\usepackage{graphicx,dcolumn,subcaption,mathtools,epsfig}

\usepackage{braket}
\usepackage{siunitx}
\usepackage{appendix}

\usepackage{amsmath}
\usepackage{amssymb}
\usepackage{amsbsy}
\usepackage[mathscr]{eucal}
\usepackage{mathrsfs}
\usepackage{bbm}
\usepackage{cancel}

\usepackage{footnotebackref}

\usepackage{rotating}

\usepackage[]{float}
\usepackage[font=small, labelfont=bf]{caption}

\usepackage{slantsc}
\usepackage{xspace}

\usepackage{setspace}
\usepackage{scalefnt,pstricks}

\usepackage{multirow}
\usepackage{booktabs}
\usepackage{tabularx}
\usepackage[normalem]{ulem}
\usepackage{color}
\usepackage{microtype}
\usepackage{amsfonts,amsthm,bm}

\usepackage{scalerel}
\usepackage{listings}

\usepackage[tikz]{bclogo}
\usepackage{tikz-feynman}
\usepackage{verbatim}
\usetikzlibrary{arrows,shapes}
\usepackage{afterpage}
\usepackage{enumitem}

\usepackage{cleveref}
\crefname{figure}{figure}{figures}\Crefname{figure}{Figure}{Figures}
\crefname{table}{table}{tables}\Crefname{table}{Table}{Tables}
\crefname{equation}{Eq.}{Eqs.}\Crefname{equation}{Eq.}{Eqs.}
\crefname{section}{section}{sections}\Crefname{section}{Section}{Sections}
\crefname{subsection}{section}{sections}\Crefname{subsection}{Section}{Sections}
\crefname{appendix}{appendix}{appendices}\Crefname{appendix}{Appendix}{Appendices}

\providecommand{\href}[2]{#2}

\newcommand{\bbH}{\ensuremath{b \bar b H}}

\newcommand{\D}{\mathrm{d}}

\newcommand{\order}[1]{{\cal O}\left(#1\right)}

\newcommand{\as}{\alpha_s}

\newcommand{\mh}{{m_{\text{\scalefont{0.77}H}}}}

\newcommand{\pt}{p_{\text{\scalefont{0.77}T}}}

\newcommand{\ptH}{p_{\text{\scalefont{0.77}T,$H$}}}

\newcommand{\yH}{{y_{\text{\scalefont{0.77}$H$}}}}

\newcommand{\muF}{{\mu_{\text{\scalefont{0.77}F}}}}
\newcommand{\muR}{{\mu_{\text{\scalefont{0.77}R}}}}

\newcommand{\noun}[1]{{\scshape #1}}

\newcommand{\POWHEGBOXRES}{\noun{Powheg-Box-Res}}

\newcommand{\minnlo}{{\noun{MiNNLO$_{\rm PS}$}}\xspace}

\newcommand{\OpenLoops}{{\noun{OpenLoops}}\xspace}

\newcommand{\citere}[1]{Ref.\,\cite{#1}}      \newcommand{\citeres}[1]{Refs.\,\cite{#1}}
   \newcommand{\eqn}[1]{\cref{#1}}

\newcommand{\MSbar}{\mathrm{\overline{MS}}}

\usepackage{etoolbox}
\makeatletter
\patchcmd{\@sect}{#8}{\boldmath #8}{}{}
\let\ori@chapter\@chapter
\def\@chapter[#1]#2{\ori@chapter[\boldmath#1]{\boldmath#2}}
\makeatother

\title{
Anatomy of quark-mass power corrections in associated Higgs-boson production with heavy flavours
}
\preprint{
  \begin{flushright}
    MPP-2026-235 \\
  \end{flushright}
}

\author[a]{Christian Biello,}
\author[b]{Rhorry Gauld,}
\author[b,c]{Aparna Sankar,}
\author[d]{Marius Wiesemann}
\author[b,c]{and Giulia Zanderighi}

\affiliation[a]{Institute for Theoretical Physics, ETH Zurich, 8093 Z\"urich, Switzerland}
\affiliation[b]{Max-Planck-Institut f\"ur Physik, Boltzmannstra{\ss}e 8, 85748 Garching, Germany}
\affiliation[c]{Technical University of Munich, TUM School of Natural Sciences, Physics Department, James-Franck-Stra{\ss}e 1, 85748 Garching, Germany}
\affiliation[d]{Department of Physics, TU Dortmund University, Otto-Hahn-Stra{\ss}e 4, 44227 Dortmund, Germany}

\emailAdd{cbiello@phys.ethz.ch}
\emailAdd{rgauld@mpp.mpg.de}
\emailAdd{aparna@mpp.mpg.de}
\emailAdd{marius.wiesemann@tu-dortmund.de}
\emailAdd{zanderi@mpp.mpg.de}

\abstract{
We investigate Higgs-boson production in association with a heavy-quark pair, focusing on the role of sub-leading power corrections in the quark mass.
We isolate these contributions numerically in a gauge-invariant and fully differential manner up to third order in the strong coupling by subtracting the quasi-collinear logarithmic terms from the massive-scheme calculation. 
We validate the procedure through a scan over small quark masses, which also allows us to extract the finite massless contribution. Building on this separation, we construct a General-Mass Variable Flavour Number Scheme (GMVFNS) for $b\bar b H$ production by supplementing the five-flavour-scheme prediction with the isolated power corrections.
This provides a fully differential matching of flavour schemes for $b\bar b H$ production within a GMVFNS at fixed-order accuracy in QCD. 
We study the impact of power corrections on the Higgs-boson rapidity and transverse momentum distributions, and on the total inclusive cross-section at third order in the strong coupling.
We also assess the impact of power corrections on $b$-jet related observables, as well as on similar observables in $c\bar c H$ production.

}


\begin{document}

\maketitle
\flushbottom

\section{Introduction}
\label{sec:intro}

Predictions for hard-scattering processes at hadron colliders rely on collinear factorisation~\cite{Collins:1989gx,Collins:2011zzd}. The parton distribution functions (PDFs) absorb the collinear singularities of the massless partonic calculation, and their dependence on the factorisation scale is governed by DGLAP evolution~\cite{Gribov:1972ri,Altarelli:1977zs,Dokshitzer:1977sg}. Heavy quarks, whose masses are larger than the QCD energy scale $\Lambda_{\rm QCD}$, introduce an additional perturbative scale into this picture. The way in which the quark
mass is treated relative to the hard scale is a choice of scheme~\cite{Collins:1978wz,Collins:1998rz}.

At the LHC, predictions are typically performed in a variable-flavour-number scheme (VFNS), in which the number of active quark flavours depends on the energy scale. The choice of the maximum number of active flavours specifies the scheme. Quarks not included among the active flavours are treated as massive, i.e. their masses are retained in the hard-scattering matrix elements.\footnote{Heavy quarks treated as massless at the hard scale become active at a scale of the order of their mass, requiring threshold matching of the PDFs and the strong coupling.}

Two schemes commonly used for predictions that involve bottom quarks are the
four-flavour scheme (4FS) and the five-flavour scheme (5FS).
In the 4FS the maximum number of active massless quarks is four, and the bottom
quark is treated as a massive particle that does not contribute to the evolution
of the PDFs or the strong coupling.
This scheme represents a natural choice when the energy scale $Q$ of the
scattering process is of the order of the bottom-quark mass $m_b$, e.g. close to the production threshold, or for differential observables such as the transverse momentum of a $b$(-jet) or recoiling system, such that
power corrections in $m_b/Q$ are of order one.
When $Q\gg m_b$, logarithmic corrections of the form $\ln(Q^2/m_b^2)$, arising
e.g.\ from quasi-collinear splittings $g\to b\bar b$, become large and spoil the
perturbative convergence of the 4FS prediction.
These logarithms can be resummed by treating the bottom quark as massless above
a threshold scale of order $m_b$, and including it as an active parton in the
evolution of both the PDFs and the strong coupling.
The 5FS achieves exactly this, at the cost of neglecting power corrections in
$m_b/Q$.
The bottom-quark PDF and the matching of the other PDFs across the threshold
are determined perturbatively by the massive operator matrix elements
(OMEs)~\cite{Buza:1995ie,Buza:1996wv,Bierenbaum:2007qe}, known at three loops in
the space-like configuration~\cite{Bierenbaum:2009mv,Ablinger:2014vwa,Ablinger:2014nga,Ablinger:2014lka,Ablinger:2023ahe,Ablinger:2024xtt,Ablinger:2025xqr},
and DGLAP evolution then resums the logarithms to all orders.
The same discussion applies to the charm quark, with the 3FS and 4FS in place of
the 4FS and 5FS.
We refer to the scheme in which the heavy quark is treated as massive as the massive (or decoupling) scheme, and to the scheme in which it is treated as massless in the hard-scattering matrix elements as the massless scheme, or zero-mass variable-flavour-number scheme (ZMVFNS).

For scattering processes at the LHC involving the production of bottom quarks, different regions of phase space can probe different hierarchies between the characteristic hard scale ($Q$) and the bottom-quark mass. In regions where \(Q\gg m_b\), the resummation of quasi-collinear logarithms \(\ln(m_b^2/Q^2)\) becomes important, while in regions where \(Q\sim m_b\), finite-mass power corrections cannot be neglected. A reliable description across the full phase space therefore requires combining the advantages of the massless and massive schemes for bottom quarks, with analogous considerations applying to the charm-quark mass in some cases.
A solution to this problem is
 the general-mass variable-flavour-number scheme (GMVFNS), which overcomes the limitations of both schemes by combining their advantages: it retains the all-order resummation of collinear logarithms while incorporating finite quark-mass effects. Several GMVFNS prescriptions have been developed, initially for deep-inelastic scattering and open heavy-flavour production:  the ACOT scheme and its simplified variants~\cite{Aivazis:1993pi,Collins:1998rz,Kramer:2000hn,Tung:2001mv,Guzzi:2011ew,Guzzi:2024can}, the BMSN scheme~\cite{Buza:1996wv}, and the FONLL method~\cite{Cacciari:1998it,Forte:2010ta}. All these methods share a common structure: the massive and massless calculations are combined, with their overlap subtracted to avoid double counting. The different prescriptions are distinguished primarily by how they treat terms beyond the formal accuracy of the matching procedure.

Higgs-boson production in association with heavy quarks is a phenomenologically interesting example where the choice of scheme matters. In the Standard Model (SM), Higgs-boson production mediated by the bottom-quark Yukawa coupling (\(b\bar{b}H\)) accounts for approximately one percent of the total Higgs production rate~\cite{LHCHiggsCrossSectionWorkingGroup:2016ypw}. The process has been computed in the 5FS at next-to-leading order (NLO)~\cite{Dicus:1988cx,Dicus:1998hs,Balazs:1998sb,Maltoni:2003pn}, next-to-NLO (NNLO)~\cite{Harlander:2003ai} and next-to-NNLO (N$^3$LO) for the total inclusive cross section~\cite{Duhr:2019kwi}, with fully differential predictions~\cite{Buhler:2012ytl}, Higgs-plus-jet and transverse-momentum distributions~\cite{Harlander:2010cz,Harlander:2011fx,Harlander:2014hya,Mondini:2021nck} at NNLO, as well as matching with parton showers~\cite{Biello:2024vdh,Gavardi:2025zpf}. Theoretical predictions in the 4FS are more challenging due to the explicit treatment of massive bottom quarks. NLO QCD corrections have been known for two decades~\cite{Dittmaier:2003ej,Dawson:2003kb}, with subsequent developments including matching to parton showers~\cite{Wiesemann:2014ioa,Jager:2015hka} and, more recently, an extension to NNLO+PS~\cite{Biello:2024pgo}, based on a high-energy approximation of the two-loop amplitude obtained through massification~\cite{Mitov:2006xs,Wang:2023qbf} of the massless result~\cite{Badger:2021ega,Badger:2024mir}. The combination of inclusive predictions in the two schemes has been extensively investigated, leading to approaches ranging from the pragmatic Santander matching~\cite{Harlander:2011aa}, based on a weighted average of massive and massless calculations, to GMVFNS implementations within the FONLL~\cite{Forte:2015hba,Forte:2016sja,Forte:2019hjc,Duhr:2020kzd} and NLO+NNLLpart+$y_by_t$~\cite{Bonvini:2015pxa,Bonvini:2016fgf} frameworks. Those approaches combine NNLO corrections in the 5FS with NLO corrections in the 4FS, but only for the total inclusive cross section.
 Also the first matching at third order in the strong coupling has been achieved  in~\citere{Duhr:2020kzd}, i.e.\ combining the N$^3$LO in the 5FS with NLO in the 4FS for the total cross section.

The same theoretical approaches as for $b\bar{b} H$ production can be straightforwardly applied also to Higgs production in association with charm quarks ($c\bar c H$), which directly probes the charm Yukawa coupling~\cite{Perez:2015aoa,Perez:2015lra,Brivio:2015fxa,Soreq:2016rae,Bishara:2016jga,Bizon:2021nvf}. While less extensively investigated in theoretical simulations, this production mode is attracting recent interest in view of experimental efforts to constrain the charm Yukawa coupling through \(cH\) associated production~\cite{CMS:2025qmm}. Correspondingly, dedicated studies of flavour-scheme effects in $c\bar c H$ production have been recently performed in~\citere{Bevilacqua:2026zeb}.

In this manuscript, we construct a first GMVFNS for \(Q\bar QH\) production at the fully differential cross-section level that incorporates quark-mass power corrections through \(\mathcal{O}(\alpha_s^3)\), and apply it to \(b\bar bH\) and \(c\bar cH\) production at the LHC. 
Our approach builds on the GMVFNS introduced in~\citere{Gauld:2021zmq} and employs a numerical method to extract the power corrections. This method for isolating power corrections has recently been applied to \(b\bar bZ\)~\cite{Chaubey:2025lan} and \(b\bar b\) production~\cite{Gauld:2026tjk}. We decompose the massive calculation into three gauge-invariant contributions:
\begin{itemize}[label=-]
    \item  \textit{quasi-collinear logarithms}, obtained by convoluting massive OMEs with the massless partonic cross sections, and resummed to all orders in the massless calculation;
    \item \textit{a mass-independent constant}, corresponding to the genuine massless-scheme contribution in the gluon and light-quark channels;
    \item \textit{mass power corrections}, which do not have overlap with the massless prediction.
\end{itemize}
After constructing the logarithmic terms, we isolate the mass-independent constant numerically in the small-mass limit. With both terms determined, we can subtract the overlap from the massive calculation at the physical heavy-quark mass, thereby extracting the power corrections as a separate, finite, and fully differential remainder. 
The flexibility of this construction allows us to combine N$^3$LO massless predictions with power corrections through third order for the inclusive cross section without double-counting issues. In addition, for the first time, we extend this matching to the differential level at fixed perturbative order, with NNLO massless predictions and power corrections through third order for $Q\bar Q H$ distributions.

The manuscript is organised as follows. \Cref{sec:method} introduces the decomposition of our GMVFNS calculation, together with the required technical ingredients: the NLO massive calculation, the logarithmic subtraction built from the OMEs, and the massless calculation, for which we derive a $q_T$-slicing formulation inspired by the \minnlo{} formalism~\cite{Monni:2019whf,Monni:2020nks} and compare it with alternative slicing and local-subtraction methods. In \cref{sec:constants} the decomposition is validated through the heavy-quark mass scan, at $\order{\as^2}$ against the differential NNLO massless calculation and at $\order{\as^3}$ against the inclusive N$^3$LO result, where the massless constant is extracted with a fit procedure. \Cref{sec:bbh} presents the GMVFNS predictions for $\bbH$ production, for integrated cross sections and differential distributions including fiducial $b$-jet observables, with power corrections at $\order{\as^2}$ and $\order{\as^3}$. The interference contribution proportional to the product of the top-quark ($y_t$) and bottom-quark ($y_b$) Yukawa couplings is discussed in \cref{sec:ybyt}. Similarly to the bottom-quark case, we present power corrections at the charm-quark mass in \cref{sec:cch}. We conclude in \cref{sec:conclusions}. Some details on the \minnlo{}-inspired derivation of the $q_T$-slicing formula are given in~\cref{app:qtslicing}. A comparison with existing results for the total inclusive cross section is presented in~\cref{app:Inclusive}.

\section{Methodology}\label{sec:method}

The purpose of this section is to describe how the power
corrections are isolated
numerically from the massive calculation, in a gauge-invariant and fully differential manner. We describe how all the ingredients are obtained and present the perturbative methods employed to extract them.

For a given observable, defined through an infrared-safe measurement function on the $Q\bar Q H$ final state, we introduce the heavy-quark mass decomposition of the massive calculation at a given order $\as^n$,
\begin{align}
\label{eq:massslicing}
\D\sigma^{(n)}_{M}(m_Q) \;=\; \D\sigma^{(n)}_{L}(m_Q) \;+\; \D\sigma^{(n)}_{0} \;+\; \D \sigma_{\rm PC}^{(n)}(m_Q)\,,
\qquad \D \sigma_{\rm PC}^{(n)}(m_Q)\xrightarrow{\;m_Q\to0\;}0\,.
\end{align}
Here, $\D\sigma^{(n)}_{M}$ denotes the massive-scheme result, while $\D\sigma^{(n)}_{L}$ collects the logarithmic dependence on the quark mass at fixed perturbative order. These are precisely the logarithmic contributions resummed to all orders in the massless scheme through the heavy-quark PDFs. 
We build the logarithmic cross section $\D\sigma^{(n)}_{L}$ making use of the $\MSbar$ scheme decoupling terms for PDFs and the strong coupling.
Consequently, from $n = 3$, mass-independent decoupling terms are also present in this term.
In this way, $\D\sigma^{(n)}_{0}$ is the genuine massless-scheme contribution, matching the gluon- and light-quark-initiated channels of the massless-scheme calculation.
It can be computed either directly in the massless theory, where collinear singularities require mass factorisation, or extracted from the massive theory as follows
\begin{align}\label{eq:masslimit}
    \D\sigma^{(n)}_{0}
    =\lim_{m_Q\rightarrow0}
    \left[
        \D\sigma^{(n)}_{M}(m_Q)
        -\D\sigma^{(n)}_{L}(m_Q)
    \right]\,.
\end{align}
Finally, $\D\sigma_{\rm PC}^{(n)}$ collects the power corrections encoded in the massive calculation, which are completely independent of the massless prediction. These contributions vanish in the small-mass
limit, although they contain power-suppressed logarithms. One central element of this work is the numerical isolation of the power corrections as follows,
\begin{align} \label{eq:PC}
    \D\sigma_{\rm PC}^{(n)}(m_Q)=\D\sigma^{(n)}_{M}(m_Q) - \D\sigma^{(n)}_{L}(m_Q) - \D\sigma^{(n)}_{0}\,,
\end{align}
at leading ($n=2$) and next-to-leading ($n=3$) order. Their addition to the massless calculation allows us to obtain a consistent matching of massive and massless calculations, which results in an accurate, fully differential description of the process over the entire phase space. 

The power corrections obtained via \cref{eq:PC} for a quark of mass $m_Q$ in a theory with $n_l$ light quark flavours can straightforwardly be added to the corresponding prediction in the theory with $(n_l+1)$ flavours. Since the power corrections  completely vanish in the massless calculation, the two contributions can be included at different perturbative accuracies. In $Q\bar QH$ production, we define a general-mass variable-flavour-number scheme (GMVFNS) as follows
\begin{align}
\label{eq:GMVFNS}
\D\sigma_{\rm GMVFNS}^{[Q\bar{Q}H](m,n)} = \sum_{i=0}^m\D\sigma_{\rm ZMVFNS}^{(i)} + \sum_{j=2}^n\D\sigma_{\rm PC}^{(j)}(m_Q)\,,
\end{align}
where $m$ and $n$ denote the perturbative order in the strong coupling of the massless prediction and of the power corrections, respectively.

\cref{eq:GMVFNS} does not explicitly keep the dependence of the ZMVFNS prediction on $m_Q$, although an implicit dependence arises through the use of a heavy-flavour threshold for the $b$ quark in the evolution of the PDFs and $\alpha_s$ within the ZMVFNS. It is precisely this use of evolved PDFs and $\alpha_s$ that enables the resummation of collinear logarithms associated with the heavy-quark mass to all orders. The combination in \cref{eq:GMVFNS} is therefore most naturally performed by expressing the power corrections in terms of ZMVFNS inputs. Note that, when the power corrections are computed to NLO, this construction can be carried out for a single heavy-flavour quark type at a time. In particular, this can be employed to obtain a GMVFNS prediction for both $c\bar{c}H$ and $b\bar{b}H$ production. The method of extracting power corrections according to \cref{eq:PC} can also readily be applied to $t\bar{t}H$ production, allowing one to quantify the role of top-quark mass effects on differential scattering rates.

\subsection{Massive calculation} 
Since we are interested in the extraction of power corrections up to NLO, we compute $Q\bar Q H$ production in the decoupling scheme at $\mathcal{O}(\alpha_s^3)$. We have implemented the NLO QCD corrections to $pp\rightarrow Q\bar Q H$ by building a dedicated {\texttt{C++}} code where the infrared singularities are handled with the Catani--Seymour (CS) dipole subtraction method for massive partons~\cite{Catani:1996vz,Catani:2002hc}. All tree-level amplitudes are obtained from \OpenLoops, while the one-loop virtual finite remainder is evaluated analytically using the result of~\citere{Dittmaier:2003ej}, as implemented in~\citere{Jager:2015hka}. The corresponding {\texttt{C++}} implementation has been benchmarked against \OpenLoops. Throughout our analysis, we keep the $y_Q^2$ contribution and the interference with top-quark Yukawa diagrams explicitly separated. The heavy-quark mass
entering the kinematics is the pole mass, whereas the Yukawa coupling is renormalised in the $\MSbar$ scheme. The implementation was validated over a large range of quark masses against that of \POWHEGBOXRES{}~\cite{Jezo:2015aia,Biello:2024vdh}, based on the Frixione--Kunszt--Signer (FKS) subtraction method~\cite{Frixione:1995ms,Frixione:2007vw}.
A core feature of the {\texttt{C++}} implementation of the massive calculation is that its integration remains efficient and stable towards small quark masses, where quasi-collinear contributions are logarithmically enhanced, $\propto \ln(\hat{s}/m_Q^2)$. 
This is achieved by partitioning the Born and real-emission phase space with smooth sector functions
\begin{equation}
      S_k = \frac{w_k}{w_Q + w_{\bar Q}} , \qquad
      w_k = \frac{1}{d_{1k}} + \frac{1}{d_{2k}} , \qquad
      d_{ik} = 2\, p_i \cdot p_k , \qquad k = Q, \bar Q ,
\end{equation}
with $p_{1,2}$ the incoming momenta. When heavy quark $k$ becomes quasi-collinear to either incoming parton, $w_k \sim 1/m_Q^2$ dominates over the weight of the other heavy quark, $\sim 1/\hat{s}$, so that $S_k \to 1$ and the other sector function vanishes.
Each sector is integrated separately, with a phase-space mapping that samples the polar angle of that heavy quark directly, peaked in both beam directions; since $S_Q + S_{\bar Q} = 1$, the sum of the two sectors is the full result.

\subsection{Logarithmic subtraction} \label{sec:logs}
The logarithmic subtraction is constructed from the perturbative expansion of the heavy-quark PDF in
terms of the light-parton PDFs, which is governed by the massive space-like OMEs, and reads
\begin{align}\label{eq:FObPDF}
    f^{\rm FO}_{Q}(x,\muF) \;=\; \left(\frac{\alpha_s}{2\pi}\right)\,A^{(1)}_{Qg}\otimes f_g
\;+\; \left(\frac{\alpha_s}{2\pi}\right)^2\Big[A^{(2)}_{Qg}\otimes f_g + A^{(2)}_{Qq}\otimes f_\Sigma\Big] + \order{\alpha_s^3}\,,
\end{align}
where $f_g$ and $f_\Sigma=\sum_{1}^{n_l}\big(f_q+f_{\bar q}\big)$ are the gluon and light-quark singlet PDFs, respectively. Here, we used that $A^{(2)}_{Qq}=A^{(2)}_{Q\bar q}$ is the same for all light flavours, so that it can be convoluted directly with the light-quark singlet PDF. We stress that the perturbative OME coefficients are expanded in the $\alpha_s/(2\pi)$ coupling, according to our notation.\footnote{Our implementation of the OMEs has been cross-checked against the library \texttt{libome}~\cite{Ablinger:2025joi}.}
The threshold kernel at one loop is governed by the LO splitting function,
\begin{align}
    A^{(1)}_{Qg}(z)=T_R\big[z^2+(1-z)^2\big]\,L\,,
\end{align}
with $L\equiv\ln(\muF^2/m_Q^2)$, while the two-loop OMEs $A^{(2)}_{Qg}$, $A^{(2)}_{Qq}$ are polynomials of degree two in $L$, also including mass-independent constant terms in the form given in \citere{Buza:1996wv}.\footnote{We note that the arXiv version of~\citere{Buza:1996wv} contains a
typographical error, which is corrected in the published journal version. In particular, in the $C_A T_R$ component of Eq.~(B.3), the term proportional to $\big[{\rm Li}_2(-z) + \ln z \ln(1+z)\big]$ has the coefficient $(16 + 16z^2)$ instead of $(16z + 16z^2)$. See~\cref{app:Inclusive} for details.} Since $\D\sigma_L^{(n)}$ must capture the mass logarithms of the massive calculation at fixed order, it can be obtained by a perturbative expansion of the resummed massless prediction. Precisely, the convolution of the OMEs with the light-parton PDFs and the massless short-distance kernels reproduces such logarithmic content at fixed order.
 Explicitly, at $\order{\alpha_s^2}$,
\begin{align}
    \label{eq:L2}
\D\sigma^{(2)}_L \;&=\; \left(\frac{\alpha_s}{2\pi}\right)^2  \Big\{ f_g \otimes A^{(1)}_{Qg}\otimes \D\hat\sigma^{(0)}_{Q\bar Q}\otimes A^{(1)}_{Qg} \otimes f_g \nonumber \\
&\qquad\qquad\quad
\;+\; f_g \otimes \D\hat\sigma^{(1)}_{gQ}\otimes A^{(1)}_{Qg} \otimes f_g +(\text{perm.}) \Big\} \,,
\end{align}
where $(\text{perm.})$ denotes permutations of the partonic initial states as well as the exchange $Q\leftrightarrow\bar Q$. In the above equation, $\D\hat\sigma^{(1)}_{gQ}$ is the partonic $gQ$ contribution to Higgs-boson production in both the resolved and unresolved region of the emitted (heavy) quark. The required cross-section inputs are readily obtained from a LO calculation of $\D\hat\sigma^{(0)}_{Q\bar Q}$ and from a dipole-subtraction implementation of the NLO coefficient $\D\hat\sigma^{(1)}_{gQ}$ in the massless scheme. At $\order{\as^3}$ the structure is
\begin{align}
\label{eq:L3}
\D\sigma^{(3)}_L \;=\; \left(\frac{\alpha_s}{2\pi}\right)^3\Big\{ & f_g \otimes A^{(1)}_{Qg}\otimes \D\hat\sigma^{(2)}_{Qg}\otimes f_g
\;+\; f_g \otimes A^{(1)}_{Qg}\otimes \D\hat\sigma^{(2)}_{Qq}\otimes f_\Sigma
\nonumber\\
& \;+\; \big[f_g \otimes A^{(2)}_{Qg}+f_\Sigma \otimes A^{(2)}_{Qq}\big]\otimes \D\hat\sigma^{(1)}_{Qg}\otimes f_g \nonumber\\
& \;+\; f_g\otimes A^{(1)}_{Qg}\otimes \D\hat\sigma^{(1)}_{Q\bar Q}\otimes A^{(1)}_{Qg}\otimes f_g \nonumber\\
&\;+\; \big[f_g \otimes A^{(2)}_{Qg}+f_\Sigma \otimes A^{(2)}_{Qq}\big]\otimes \D\hat\sigma^{(0)}_{Q\bar Q}\otimes A^{(1)}_{Qg} \otimes f_g
\;+\; ({\rm perm.})\Big\}\,.
\end{align}
We stress that each partonic cross section $\D\hat\sigma^{(k)}_{ab}$ is labelled only by its initial state $ab$ and includes all virtual and real corrections at order $\as^k$, summed over all final states allowed at that order. 
We emphasise that the quantities appearing on the right-hand side of~\cref{eq:L3} depend on the renormalisation scheme, in particular on the number of active flavours. Since the predictions, including the massive component, are obtained using a 5FS set of PDFs, as described in~\cref{sec:setup}, all PDFs and couplings are evaluated in the massless $(n_\ell+1)$-flavour scheme, with $n_\ell=4$. Therefore, first-order scheme conversions must be applied to the OMEs and couplings through the corresponding decoupling relations to account for the difference in the number of active flavours.
The OMEs of Ref.~\cite{Buza:1996wv} are expanded in $\alpha_s^{(n_l+1)}(\mu^2)$, i.e.\ the heavy quark is not decoupled from the running coupling, while they are convoluted with $n_l$-flavour PDFs.

With the correct scheme alignment, $\D\sigma_L^{(3)}$ reproduces by construction the complete quasi-collinear logarithmic enhancement of the massive calculation at order $\mathcal{O}(\alpha_s^3)$, rendering the small-heavy-quark-mass limit of $\D\sigma_M^{(3)}-\D\sigma_L^{(3)}$ finite. The numerical finiteness of this limit provides a validation of the construction and implementation of the logarithmic subtraction $\D\sigma_L^{(3)}$.

The hard contributions in~\cref{eq:L3} are computed in the massless scheme and require some coefficient functions for Higgs-boson production in quark--anti-quark annihilation up to NNLO. These fixed-order inputs are obtained using different perturbative methods, which are discussed in the following section.

\subsection{Massless calculation}
Several massless contributions enter the extraction of the power corrections, 
as indicated in Eq.~\eqref{eq:L3}, and a subset of partonic channels is also required to obtain $\D\sigma^{(n)}_{0}$ when extracting the power corrections of the massive calculation according to Eq.~\eqref{eq:PC}.
With this in mind, we have performed a complete differential NNLO massless calculation. 
To this end, we have derived a $q_T$-slicing formulation within the \minnlo{} formalism~\cite{Monni:2019whf,Monni:2020nks}, allowing us to reuse the ingredients of the corresponding \minnlo{} implementation~\cite{Biello:2024vdh} including a separation of each partonic channel. 
The heavy-flavour-initiated channels provide the coefficient functions required for the logarithmic subtraction: \eqref{eq:L2} involves the LO \(Q\bar Q\) and NLO \(Qg\) coefficients, while \eqref{eq:L3} requires the NLO \(Q\bar Q\) and NNLO \(Qg\) ones convoluted with the one-loop OMEs. The non-\(Q\)-initiated channels instead benchmark the mass extrapolation at \(\mathcal O(\alpha_s^2)\): the NNLO \(gg\) coefficient directly determines \(\D\sigma_0^{(2)}\), providing a validation of its extraction from the small-mass limit.

\subsubsection{\minnlo{}-inspired $q_T$-slicing} 
We derive the $q_T$-slicing approach at NNLO in terms of the \minnlo{} ingredients. 
We stress that this approach is completely equivalent to the original $q_T$-slicing formulation of \citere{Catani:2007vq}. However, it allows us to translate and directly reuse our \minnlo{} implementation in the context of fixed-order calculations at NNLO.
Starting from the additive matching of the resummed transverse-momentum spectrum of the colour-singlet system $\rm X$ (here the Higgs boson, with invariant mass $M=\mh$), differential in the Born phase space $\Phi_{\rm B}$, with the NLO calculation for $\rm X+{\rm jet}$ (XJ), the fully differential NNLO cross section can be written as
\begin{equation}
\label{eq:qtmaster}
\D\sigma^{\rm NNLO}_{\rm X}=\int_0^{\pt^{\max}}\D\pt\,\frac{\D\sigma^{\rm res}}{\,\D\pt}
+ \D\sigma^{\rm NLO}_{\rm XJ}\Big|_{\mu_{\rm FO}}
-\int_0^{\pt^{\max}}\D\pt\left[\frac{\D\sigma^{\rm res}}{\D\pt}\right]_{\order{\as^2},\,\mu_{\rm FO}},
\end{equation}
where $\pt^{\max}$ is the kinematical bound of the transverse-momentum integral and the calculation of $\D\sigma^{\rm NLO}_{\rm XJ}$ is obtained using any suitable subtraction technique. 
The second and third terms on the right-hand side of \eqn{eq:qtmaster} are computed at the scale $\mu_{\rm FO}$, which can be set to any hard scale $\mu_{\rm FO}\sim M$ in the fixed-order calculation. In the first and last terms of the equation above, which originate from the analytic resummation, we keep the dependence on the Born phase space $\Phi_B$ implicit.
The resummed spectrum (differential only in $\pt$ and $\Phi_B$)  is written in the \minnlo{} form~\cite{Monni:2019whf}
\begin{equation}
\label{eq:qtres}
\frac{\D\sigma^{\rm res}}{\D\pt}=\frac{\D}{\D\pt}\Big(e^{-\tilde S(\pt)}\,\mathcal L(\pt)\Big)=e^{-\tilde S(\pt)}\,D(\pt)\,,
\end{equation}
with $\tilde S$ the Sudakov radiator, $\mathcal L$ the luminosity factor at NNLO containing the hard-virtual and collinear coefficient functions up to two loops convoluted with the PDFs, and $D(\pt)=\mathcal L'(\pt)-\tilde S'(\pt)\,\mathcal L(\pt)$, where the prime denotes the derivative with respect to $\pt$.
Here, the PDFs and the coupling powers beyond those entering the Born matrix element are evaluated at the scale $\mu(\pt)=\mu_{\rm FO}\,\exp(-\tilde  L(\pt))$, with a modified logarithm $\tilde L(\pt)$ vanishing at high transverse momenta,  while all Born coupling powers (specifically the Yukawa coupling in $b\bar{b}\to H$ production) are evaluated at the fixed hard scale $\mu_{\rm FO}$.

For the integral over the entire $\pt$ range, in the first term in \eqn{eq:qtmaster} we obtain the boundary term, 
\begin{align}
\int_0^{\pt^{\max}}\D\pt\,\frac{\D\sigma^{\rm res}}{\,\D\pt}=\mathcal L(\mu_{\rm FO})\,,
\end{align}
i.e.\ the fully inclusive hard-collinear function evaluated at the hard scale up to NNLO, since the Sudakov factor vanishes 
at the lower bound, yields one at the upper bound, and the scale at the upper bound reduces to the hard scale $\mu(\pt^{\max})=\mu_{\rm FO}\,\exp(-\tilde  L(\pt^{\max}))=\mu_{\rm FO}$.

The last term in \eqn{eq:qtmaster}, which cancels against the logarithmic dependence of the XJ NLO calculation, expanded to $\order{\as^2}$ is given by\footnote{Note that in this subsection, to keep the notation simple, we leave the powers of the strong coupling implicit in the coefficients, such that a coefficient $X^{(n)}$ includes a factor $\alpha_s^n$.}
\begin{equation}
\label{eq:qtsubtr}
\Big[e^{-\tilde S}D\Big]_{\order{\as^2},\mu=\mu_{\rm FO}}=D^{(1)}(\pt;\mu_{\rm FO})\big(1-\tilde S^{(1)}(\pt;\mu_{\rm FO})\big)+D^{(2)}(\pt;\mu_{\rm FO})\,,
\end{equation}
in the scale convention $\mu_{\rm FO}$ of the fixed-order calculation,
which requires re-expressing the 
perturbative coefficients of $D$, by writing $D^{(i)}(\pt;\mu_{\rm FO})$ in terms of $D^{(i)}(\pt)\equiv D^{(i)}(\pt;\mu(\pt))$. In this notation of $D^{(i)}(\pt;\mu)$, the second argument denotes the scale at which the strong coupling and the PDFs are evaluated after evolution from the starting scale of the resummation, while when $D^{(i)}(\pt)$ has only one argument it uses the transverse-momentum dependent scale $\mu(\pt)$. This scale change of the fixed-order contributions within \minnlo{} was first derived in~\citere{Gavardi:2022ixt} and subsequently cast into a compact form in~\citere{Biello:2024vdh}, leading to the so-called \texttt{FOatQ} implementation. More details are given in appendix~\ref{app:qtslicing}.

Since the second and third terms in \eqn{eq:qtmaster} are evaluated with respect to different phase spaces, such that there is no local cancellation, a small lower cutoff in the transverse momentum at $\pt=r_{\rm cut}M$ is introduced to regulate each integral. This results in a slicing formulation, whose fully differential NNLO formula reads
\begin{align}
\label{eq:qtslicing}
\D\sigma^{\rm NNLO}_{\rm X}(r_{\rm cut})&=\mathcal L(\mu_{\rm FO})
+\D\sigma^{\rm NLO}_{\rm XJ}\Big|_{\mu_{\rm FO},\, r>r_{\rm cut}} \\
&\hspace{-1cm}
-\Big[D^{(1)}(\pt;\mu_{\rm FO})\big(1-\tilde S^{(1)}(\pt;\mu_{\rm FO})\big)+D^{(2)}(\pt;\mu_{\rm FO})\Big]_{\tilde L^n J/\pt\,\to\,\tilde L^{n+1}(Mr_{\rm cut})/(n+1)} \,. \nonumber
\end{align}
A few comments are in order. The XJ NLO cross section
in the second term on the right-hand side requires a finite
slicing cut $r>r_{\rm cut}$ for any observable involving an
integration down to vanishing transverse momenta.
The subtraction term is a simple polynomial in
$\tilde L^n(\pt)/\pt$ and, upon integration with
the appropriate Jacobian factor $J(\pt)=-\pt\,\D\tilde L(\pt)/\D\pt$,
simply yields the primitive function
$\tilde L^{n+1}(Mr_{\rm cut})/(n+1)$ at the lower
boundary $Mr_{\rm cut}$, since the contribution at the
upper integration bound vanishes.
 This is discussed in more detail in \cref{app:qtslicing}.
The modified logarithm $\tilde L(\pt)$ can be chosen freely,
provided it reproduces the correct singular behaviour at small
$\pt$. Different choices affect only power-suppressed terms
in $r_{\rm cut}$. Here, we employ the canonical logarithm
$\tilde L(\pt)=L(\pt)=\ln(M/\pt)$, which is the simplest
choice.\footnote{We note that the preceding arguments in the
derivation hold for the choice
$\tilde L(\pt)=\ln(M/\pt) \Theta(M-\pt)$, which is exactly
equivalent to using $\tilde L(\pt)=\ln(M/\pt)$ in the slicing
formula. In the latter case, additional boundary terms arise,
which cancel between the first and last terms in the right-hand side of
\eqn{eq:qtmaster}.}

\eqn{eq:qtslicing} is NNLO accurate up to power corrections in $r_{\rm cut}$. The first term is the fully integrated contribution of the resummation, which provides the constants and corresponds to the hard-collinear function $\mathcal{H}$ in the original $q_T$-slicing formulation \cite{Catani:2007vq} for our choice of subtraction counterterm, the second is the above-cut cross section, i.e.\ the  XJ NLO calculation performed with CS dipole subtraction, while the last term in \cref{eq:qtslicing} is the result of the analytic integration of the perturbatively-expanded resummed cross section as derived in~\cref{app:qtslicing}. 
Up to constant contributions redistributed between the first and last terms in \eqn{eq:qtslicing}, our formulation agrees with the conventional $q_T$ subtraction~\cite{Catani:2007vq}.
Any difference is power suppressed in $r_{\rm cut}$, originating from a different treatment of the counterterm (and the specific functional choice of the logarithm).
 We have verified the correctness of~\cref{eq:qtslicing} using the analytic transverse-momentum spectrum of \citere{Harlander:2014hya} and a dedicated {\texttt{C++}} implementation for $b\bar b \rightarrow H$ production, reproducing the inclusive analytic NNLO results of \citere{Harlander:2003ai}. The slicing results show the expected $\mathcal{O}(r_{\rm cut}^2)$ dependence on the cut, and the NNLO coefficients can be extrapolated in all channels, with per-mille agreement with the analytic benchmarks for $r_{\rm cut}\sim 10^{-3}$.

\subsubsection{Alternative implementations for the constant term} 
\begin{figure}[h!]
\begin{center}
\hspace*{-1ex}\includegraphics[width=0.7\textwidth]{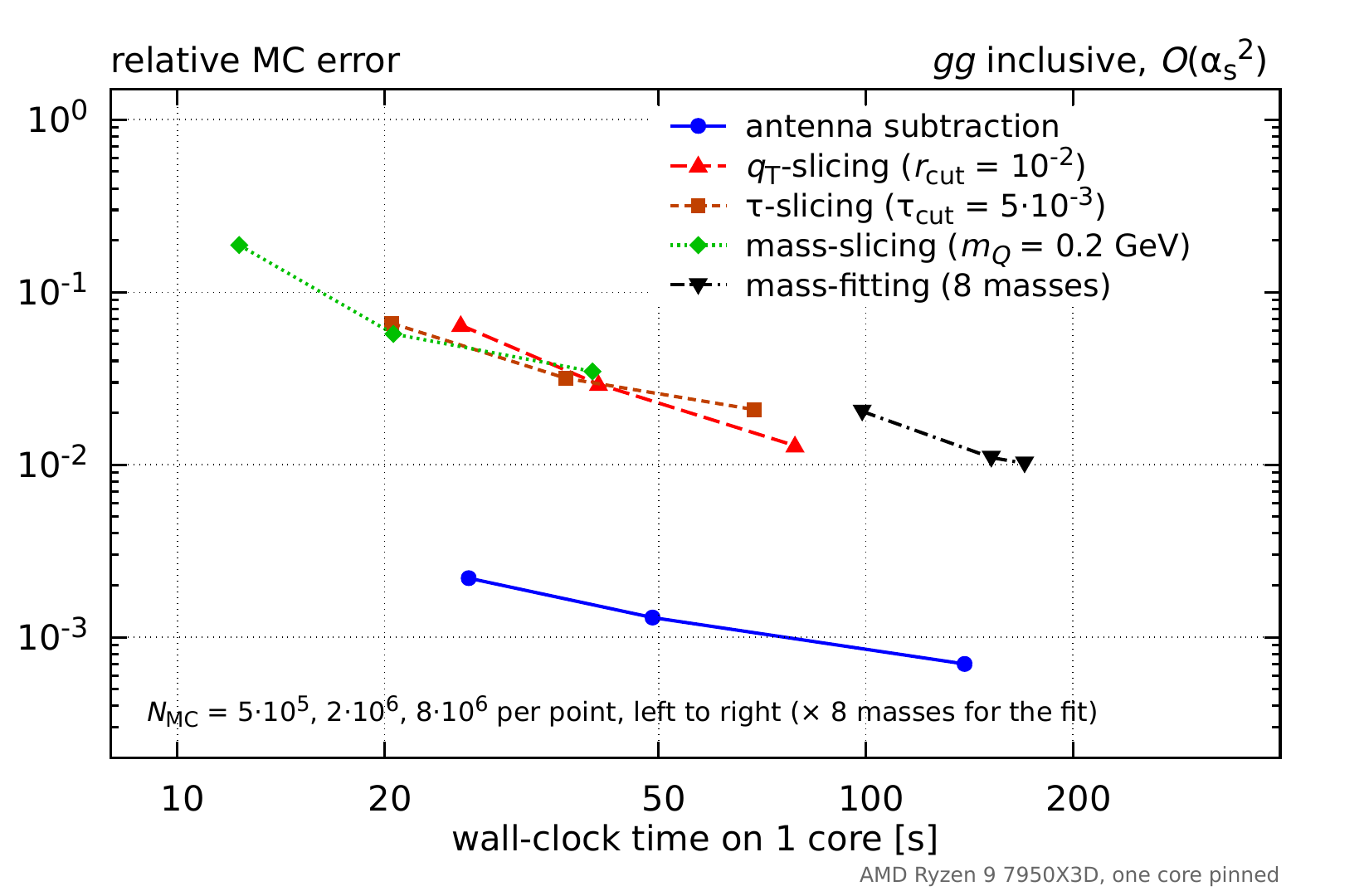}
\vspace*{1ex}
\caption{Monte Carlo stability test for the extraction of the constant massless contributions with various slicing and subtraction methods. Regarding their accuracy, all results agree with the fully inclusive analytic prediction within
their statistical uncertainties. The three points of each method correspond, from left to right, to a maximal number of Monte Carlo evaluations of $5\cdot10^5$, $2\cdot10^6$ and $8\cdot10^6$ per integration.}
\label{fig:methodcomparison}
\end{center}
\end{figure}

At $\mathcal{O}(\alpha_s^2)$, the constant contribution in the $gg$ channel has been isolated not only through $q_T$-slicing, but also using alternative slicing and subtraction methods. We have implemented, within the same code, a slicing based on the $0$-jettiness variable~\cite{Gaunt:2015pea,Boughezal:2015dva} with the below-cut contribution obtained in terms of beam, soft and hard functions from SCET factorisation. In addition, the $gg$ contribution has been extracted via an implementation in our {\texttt{C++}} code of a local NNLO subtraction based on the antenna method~\cite{GehrmannDeRidder:2005cm,Daleo:2006xa,Currie:2013vh}, with the antenna functions and integrated antennae validated against the Drell--Yan implementation of {\noun NNLOJet}~\cite{NNLOJET:2025rno,Ridder:2016nkl,Gehrmann-DeRidder:2017mvr}. Alternatively, the $gg$ constant can be isolated via the LO massive calculation and its logarithmic subtraction using~\cref{eq:masslimit}.  \Cref{fig:methodcomparison} compares the statistical uncertainty reached as a function of the computing time by the antenna subtraction (blue), by the two slicing methods based on the $q_T$ (light red) and 0-jettiness (dark red) variables and by the mass-fitting extraction of~\cref{eq:masslimit} (black), all implemented in the same code with the same phase-space parametrisation. We also include the result from the difference of massive and logarithmic subtraction at a mass value where power corrections are negligible (green). All methods converge to the analytic
result, with the local subtraction being an order of magnitude more precise at fixed computational cost. The mass-fitting
approach, whose ingredients are only tree-level matrix elements and regular convolutions, is
competitive with the slicing methods in terms of precision. We stress that this comparison is not intended to assess the accuracy of different slicing or subtraction approaches, but rather to provide a qualitative yet clear indication of the computational cost of the mass-fitting procedure to reach a sufficient \textit{precision}, compared with standard NNLO techniques, when isolating the contributions that are free of soft singularities. In particular, the $gg$ channel is not very representative of how well different slicing approaches do, while it serves as a good cross-check of our numerical extrapolation procedure to isolate the constant contributions in the quark mass.
 The advantage of the mass-fitting procedure lies in its simplicity and straightforward extension to higher orders, which allow us to isolate purely collinear N$^3$LO quantities differentially, with a combination of OMEs and $q_T$-slicing massless ingredients as follows. In~\cref{tab:methods} we summarise the methods used to compute each perturbative contribution, distinguishing the chosen methods (second column) adopted in this work for the numerical extraction of the power corrections from those used as cross-checks (third column).

\begin{table}[t]
\begin{center}
\renewcommand{\arraystretch}{1.5}
\setlength{\tabcolsep}{4pt}
\newcommand{\tabstack}[2][c]{\begin{tabular}[c]{@{}#1@{}}#2\end{tabular}}
\small
\begin{tabular}{ |l|c|c| }
\hline
\textbf{calculation}
  & \tabstack{\textbf{chosen method}\\[-0.6ex] \textbf{(exclusive in {\texttt{C++}})}}
  & \tabstack{\textbf{methods used in}\\[-0.6ex] \textbf{cross-checks}}\\
\hline
NLO massive
  & CS dipoles
  & FKS (exclusive in \POWHEGBOXRES{}) \\
\hline
NLO massless
  & CS dipoles
  & analytic (inclusive) \\
\hline
\tabstack[l]{NNLO massless,\\[-0.6ex] non-$Q$-induced channel}
  & $q_T$-slicing
  & \tabstack{$0$-jettiness slicing (exclusive in {\texttt{C++}})\\[-0.6ex] antenna subtraction (exclusive in {\texttt{C++}})\\[-0.6ex] zero-mass extrapolation (exclusive in {\texttt{C++}})\\[-0.6ex] analytic (inclusive)} \\
\hline
\tabstack[l]{NNLO massless,\\[-0.6ex] all channels}
  & $q_T$-slicing
  & \tabstack{$0$-jettiness slicing (exclusive in {\texttt{C++}})\\[-0.6ex] analytic (inclusive)} \\
\hline
\tabstack[l]{N$^3$LO massless,\\[-0.6ex] non-$Q$-induced channel}
  & zero-mass extrapolation
  & analytic (inclusive) \\
\hline
\end{tabular}
\caption{Methods used to compute the perturbative contributions, distinguishing the ones employed in the production runs from those used for validation.}\label{tab:methods}
\end{center}
\end{table}
 
\section{Extraction of the constant contributions}\label{sec:constants}

The determination of the power corrections in $m_Q$ according to \eqn{eq:PC} requires the logarithmic terms $\D\sigma_{L}^{(n)}(m_Q)$, whose derivation has been detailed in~\cref{sec:logs}, as well as the constant contributions $\D\sigma_{0}^{(n)}$. The latter can be extracted by taking numerically the zero-mass limit of the massive calculation with the logarithmic terms subtracted according to \eqn{eq:masslimit}. In this section, we apply this procedure and show in detail how we extract the constant contributions by fitting the $m_Q$ dependence and extrapolating $m_Q\to 0$. Additionally, the small-mass limit provides a stringent validation of the logarithmic subtraction, which is then used at the physical heavy-quark mass for the isolation of power corrections in~\cref{sec:bbh}. At the fully differential level, the extraction of the constant is done first at $\mathcal{O}(\alpha_s^2)$ to validate our procedure against the direct computation of the constant results and then used to obtain the $\mathcal{O}(\alpha_s^3)$ constants, which are known only at the fully inclusive level.

\subsection{Setup and conventions}\label{sec:setup}
In this manuscript, we consider proton-proton collisions at $\sqrt{s}=13.6$ TeV with $\mh=125$ GeV. We use the NNPDF4.0 NNLO PDF set with $\alpha_s(m_Z)=0.118$~\cite{Ball:2021leg}. The central renormalisation and factorisation scales are $\muR=\muF=\mh/2$. The phenomenological results focus on charm- and bottom-quark mass effects, with the pole masses set to the heavy-flavour thresholds used in the PDF fit, i.e. $m_c=1.51$ GeV and $m_b=4.92$ GeV\footnote{We stress the importance of using PDF sets with a uniform and consistent choice of heavy-quark threshold masses. In particular, the use of PDF4LHC sets would require a dedicated re-evolution of the PDFs to enforce a common heavy-quark threshold, as discussed in~\citeres{Bonvini:2016fgf,Manohar:2017eqh}.}. The heavy-quark Yukawa coupling is renormalised in the $\MSbar$ scheme and is treated independently of the pole mass entering the heavy-quark propagator and the momenta of the external heavy-quark states. In particular, we perform a four-loop evolution of the Yukawa coupling starting from the boundary values $\bar m_b(4.18~\text{GeV})=4.18~\text{GeV}$ and $\bar m_c(3~\text{GeV})=0.986~\text{GeV}$, following the LHCHWG recommendations~\cite{LHCHiggsCrossSectionWorkingGroup:2016ypw,Karlberg:2024zxx,Biello:2025ksu,Bevilacqua:2026zeb,LHCHWG:2026jav}.

\subsection{Validation at $\mathcal{O}(\alpha_s^2)$}
The decomposition of \cref{eq:massslicing} is tested by scanning the heavy-quark mass, which is treated as a free parameter in both the massive calculation and the logarithmic subtraction, while keeping the Yukawa coupling fixed at its physical value. We consider a range of \(m_Q\) values, logarithmically spaced with a common ratio chosen such that the bottom and charm pole masses of the NNPDF set both lie on the grid. The same scan therefore allows us to assess the power corrections for both \(b\bar{b}H\) and \(c\bar{c}H\) production in the following sections. Our implementation is designed to remain numerically stable for quark masses an order of magnitude below the physical charm-quark mass. At this mass value, the logarithmic terms account for more than \(95\%\) of the massive cross section, making the mass-fitting test exceptionally sensitive to numerical inaccuracies in both the massive and logarithmic calculations.

\begin{figure}[h!]
\begin{center}
\hspace*{-1ex}\includegraphics[width=0.35\textwidth,page=4]{plots/alphas2-int.pdf}\hspace*{-1ex}\includegraphics[width=0.35\textwidth,page=1]{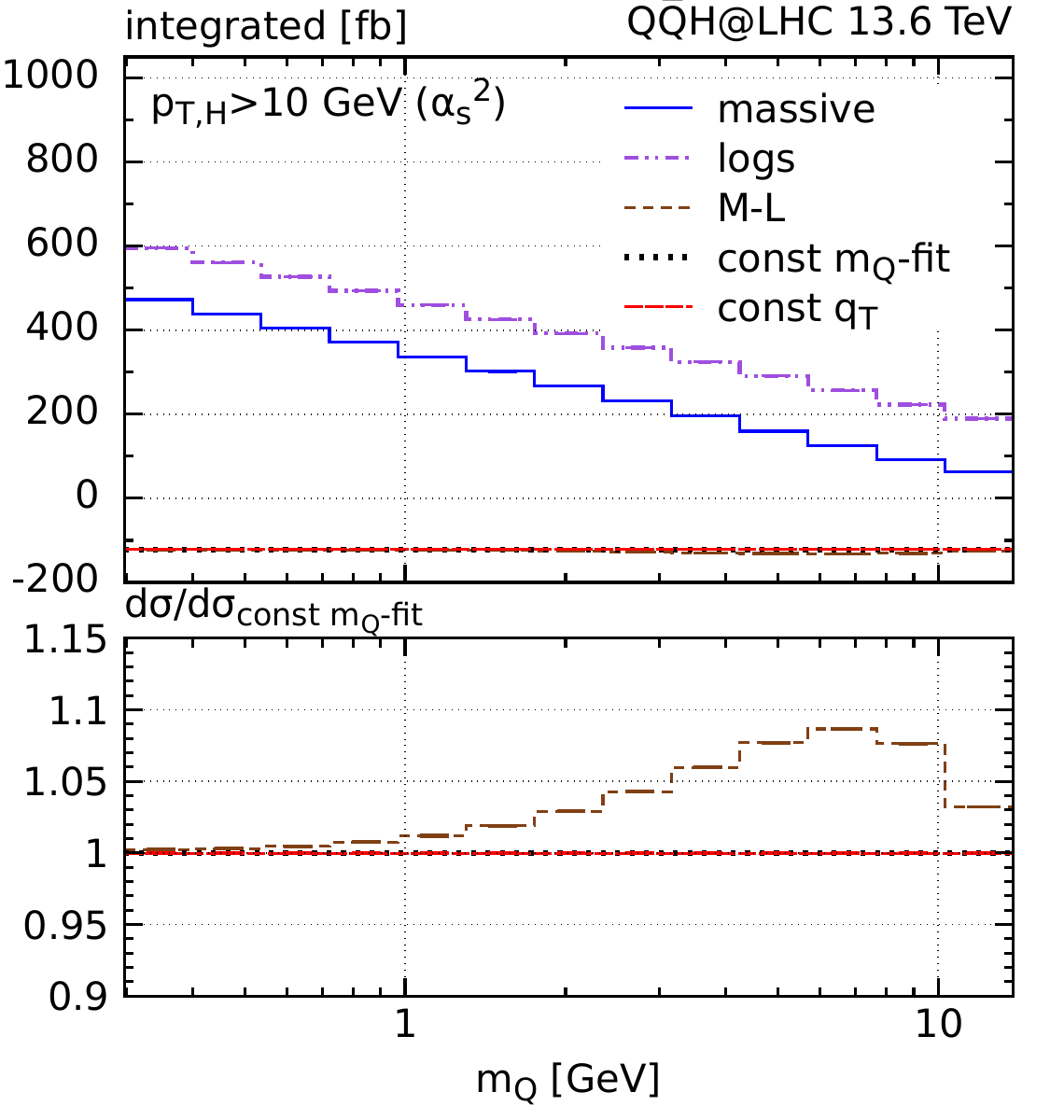}\hspace*{-1ex}\includegraphics[width=0.35\textwidth,page=3]{plots/alphas2-int.pdf}
\vspace*{1ex}
\caption{Validation of the mass-fitting procedure at $\mathcal{O}(\alpha_s^2)$ (const $m_Q$-fit) against the gluon-channel contribution from the NNLO calculation in the massless scheme, computed via $q_T$ slicing (const $q_T$). We used fixed scales $\muR=\muF=m_H/2$, while the uncertainty bands are representative of the statistical uncertainty. The left-hand plot shows the fully inclusive cross section, the middle one has a cut on $\ptH$ of 10 GeV and the right panel a cut of 20 GeV.
}
\label{fig:alphas2scan}
\end{center}
\end{figure}

At $\order{\as^2}$ all the ingredients of \cref{eq:massslicing} are available and the procedure can be validated completely at inclusive and differential level. We focus on the gluon-initiated channel, $gg\rightarrow Q\bar Q H$, which requires the quasi-collinear regulation, while $q\bar q\rightarrow Q\bar Q H$ has a very small impact and is regular in the massless limit. Note that in the final results for NLO power corrections we include all relevant contributions, including the regular ones. \Cref{fig:alphas2scan} shows the integrated $Q\bar Q H$ cross section for the LO gluon-initiated channel (blue, solid curve), the logarithmic subtraction (violet, dash-dot-dotted curve) and their difference (brown, dashed  curve) as a function of $m_Q$. We consider the fully integrated cross-section, which receives all the contributions at $\mathcal{O}(\alpha_s^2)$, as well as the cross sections with a cut on the Higgs transverse momentum, for which only part of the logarithmic subtraction contributes: the first term of~\cref{eq:L2}, which has Born kinematics with $\ptH=0$, vanishes, and only the real-emission part of the second term, in the $gQ$ channel, survives. 
The constant is extracted by fitting $M-L$ over the full grid with the ansatz
\begin{equation}
\label{eq:ansatzh}
h(\hat m_Q)=a_h+\hat m_Q^2\big(b_h+c_h\ln \hat m_Q\big)\,,
\end{equation}
where $\hat m_Q=m_Q/\text{GeV}$. The functional hypothesis reflects the expected form of the leading power corrections, with the Monte Carlo uncertainties as weights. The fitted constant $a_h$ is shown as the dotted black line, with its statistical uncertainty. We compare it with the massless computation $\D\sigma_0$, i.e. the $gg$ channel of the NNLO calculation obtained with the $q_T$ slicing (red, long-dashed line).

In~\cref{fig:alphas2scan},
we show the difference between the massive and logarithmic contributions in the case of the fully integrated cross section (left panel) and in the presence of a transverse-momentum cut on the Higgs boson of $10$ (central panel) and $20$ GeV (right panel). The difference, denoted as $M-L$ in the figure, flattens towards small $m_Q$, and the fitted constant agrees with the direct massless computation within the statistical uncertainties, both for the fully inclusive cross section and in the presence of a cut on the Higgs transverse momentum. This validates the zero-mass extrapolation procedure for integrated cross sections.

\begin{figure}[h!]
\begin{center}
\hspace*{-1ex}\includegraphics[width=0.35\textwidth, page=1]{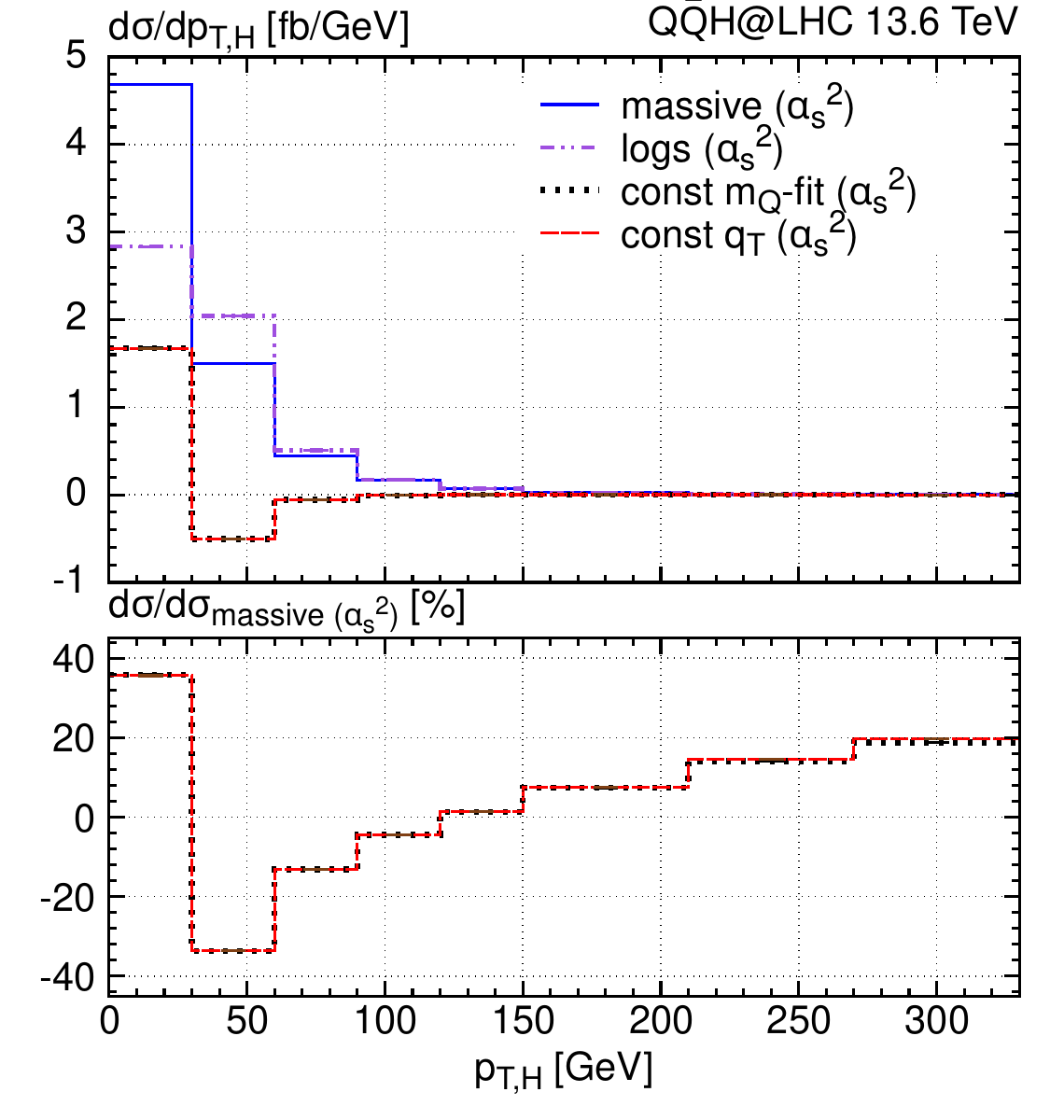}\hspace*{-1ex}\includegraphics[width=0.35\textwidth, page=2]{plots/alphas2-const.pdf}\hspace*{-1ex}\includegraphics[width=0.35\textwidth, page=3]{plots/alphas2-const.pdf}
\vspace*{1ex}
\caption{The figure shows the transverse-momentum distribution over the full range (left) and in the low-value region (centre), and the absolute-rapidity distribution (right). The plots compare the full massive result at \(\mathcal O(\alpha_s^2)\) (solid, blue) with its logarithmic contribution (dash-dot-dotted, violet) and the massless constant, extracted either through the mass-fitting extrapolation (dotted, black) or from the massless \(q_T\)-slicing calculation in the gluon channel (dashed, red). The agreement between the two extractions provides a differential validation of the mass-fitting procedure.}
\label{fig:a2const}
\end{center}
\end{figure}

The same extraction is then performed bin by bin for differential observables by fitting \cref{eq:ansatzh} to the mass scan of $M-L$ in each bin. In \cref{fig:a2const} we show the massive result at the physical mass \(m_b\) (solid, blue curve), the logarithmic subtraction at the physical mass \(m_b\) (dash-dot-dotted, violet), and the massless constant from our fit (dotted, black) and from the \(q_T\)-sliced direct massless computation (dashed, red), for the Higgs transverse momentum, including a zoomed-in view of the low-\(\ptH\) region, and for the Higgs rapidity. The constants determined from the fit and from the \(q_T\)-sliced massless computation agree within uncertainties, bin by bin. This validation provides a useful assessment of the reliability of the mass-fit procedure at this perturbative order, where the constant is known at the fully differential level from a massless calculation using NNLO technology. At the next order, we rely on the mass-fit procedure to extract the massless constant at the fully differential level.

\subsection{Extraction of the massless constant at $\mathcal{O}(\alpha_s^3)$}\label{sec:extalphas3}

At \(\order{\as^3}\), the massive calculation corresponds to the NLO cross section in the decoupling scheme, including all partonic channels. 
We extract the constant contribution by examining the small-mass limit of the difference between the massive NLO cross section and the logarithmic subtraction defined in~\cref{eq:L3}, and validate it at the level of the fully inclusive cross section against a known analytic result as implemented in the program {\tt n3loxs}~\cite{Duhr:2019kwi,Baglio:2022wzu}.

Before extracting the constant, we perform a consistency check to determine whether the data at different values of \(m_Q\) exhibit a residual logarithmic sensitivity that is not power-suppressed. To this end, we test alternative fit hypotheses that include such logarithmic contributions and find that these fits are highly disfavoured by the data and can therefore be rejected. The extrapolation uncertainty is then assessed with a
family of fit functions of $\hat m_Q=m_Q/\text{GeV}$,
\begin{equation}
\label{eq:fitfamily}
\begin{aligned}
f(\hat m_Q)&=a_f+b_f\,\hat m_Q^2+c_f\,\hat m_Q^4\,, \\
g(\hat m_Q)&=a_g+\hat m_Q^2\big(b_g+c_g\,\hat m_Q^2+d_g\ln \hat m_Q+e_g\ln^2 \hat m_Q\big)\,,\\
h(\hat m_Q)&=a_h+\hat m_Q^2\big(b_h+c_h\ln \hat m_Q\big)\,,
\end{aligned}
\end{equation}
with the Monte Carlo uncertainties of $M-L$ as weights. Fits with $\chi^2/{\rm dof}>2$ are discarded, and the constant contribution is the weighted mean of the coefficient $a$ over the accepted fits. The statistical uncertainty is taken as the smallest single-fit error, and a systematic uncertainty, given by half of the spread of the accepted constants, is added in quadrature.

\begin{figure}[t!]
\begin{center}
\hspace*{-1ex}\includegraphics[width=0.35\textwidth]{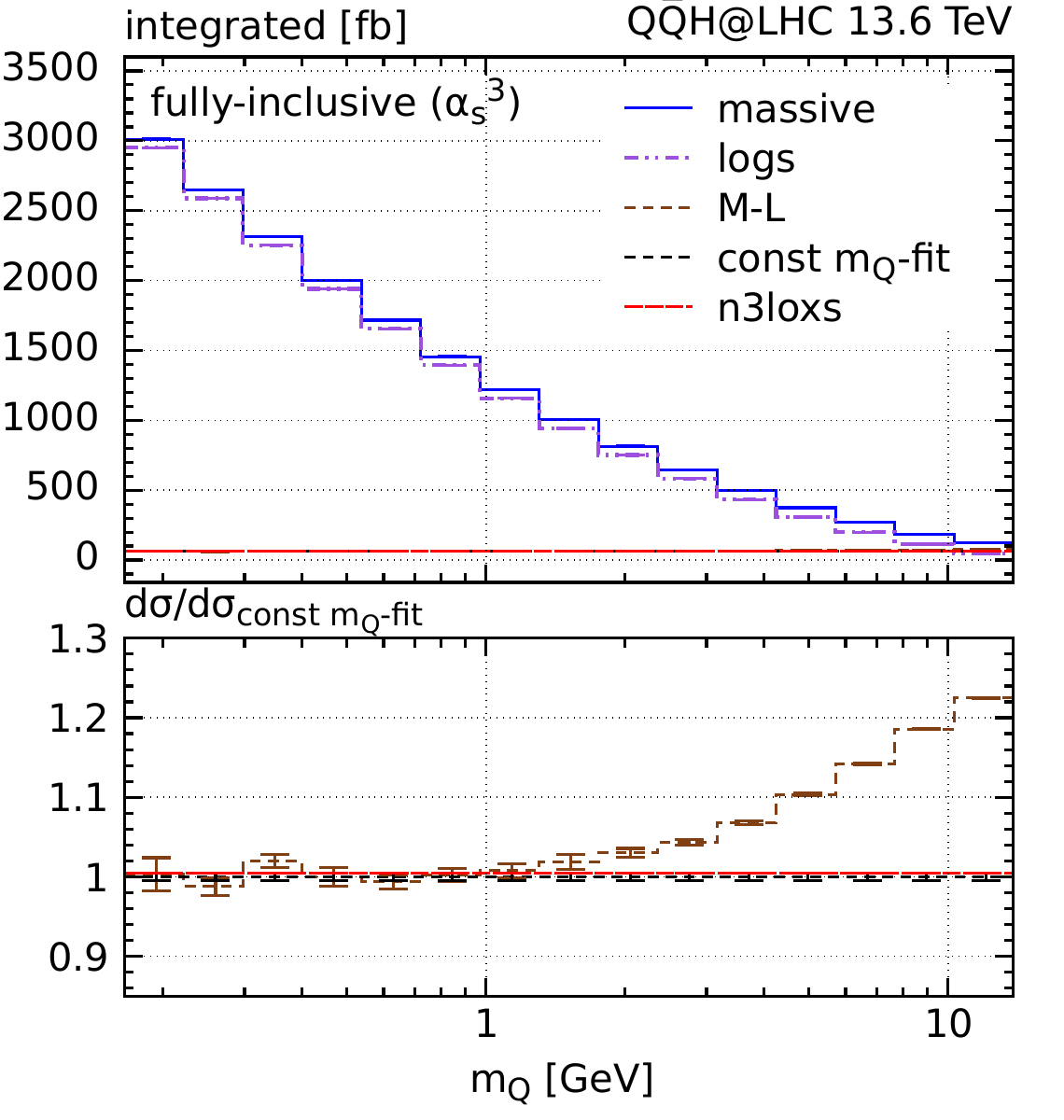}\hspace*{-1ex}\includegraphics[width=0.35\textwidth]{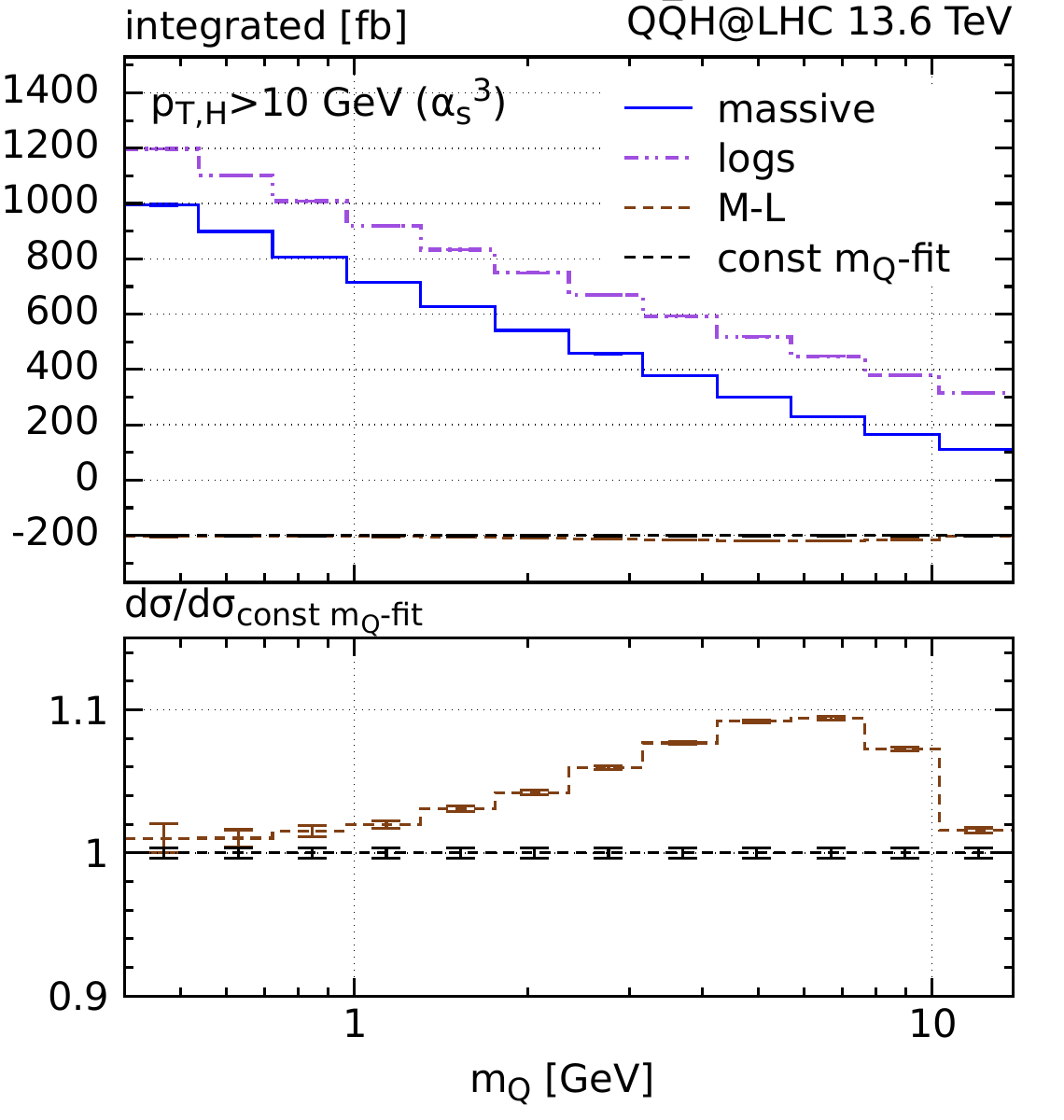}\hspace*{-1ex}\includegraphics[width=0.35\textwidth]{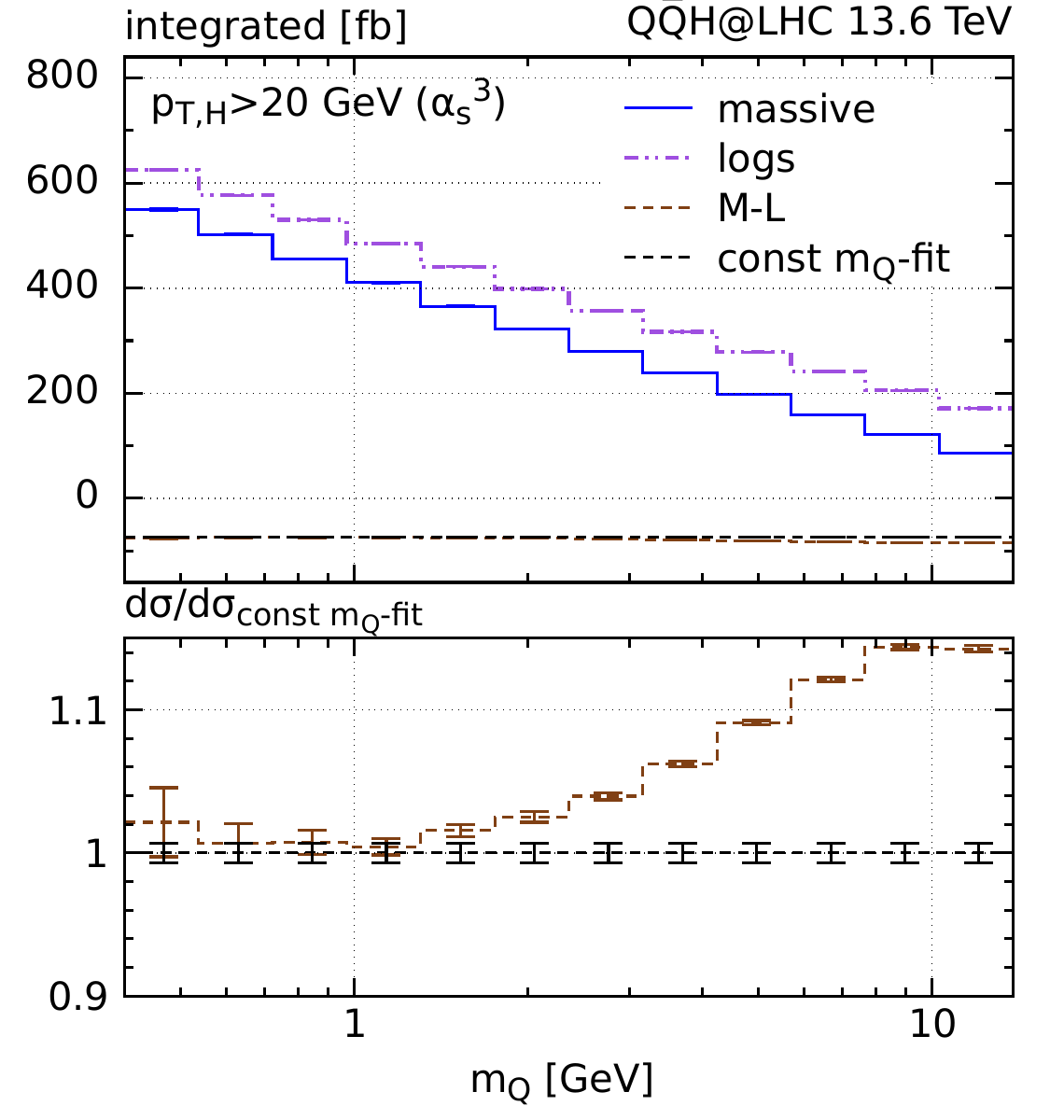}
\vspace*{1ex}
\caption{The left-hand plot shows the fully inclusive cross section, the middle one has a cut on $\ptH$ of 10 GeV and the right panel a cut of 20 GeV, for different values of the heavy-quark mass $m_Q$. The mass-fitting procedure is illustrated here at \(\mathcal{O}(\alpha_s^3)\), starting from the massive NLO calculation (solid, blue) and the logarithmic subtraction at the same order (dash-dot-dotted, violet), and taking their difference (dotted, brown) as the input to the zero-mass extrapolation.
The fitted constant at $m_Q=0$ (dotted, black) is a genuine contribution that appears at N$^3$LO in the massless scheme (solid, red): together with the perturbative logarithms, it represents the overlap between the massive NLO and massless N$^3$LO calculations.}
\label{fig:alphas3const}
\end{center}
\end{figure}

For the fully inclusive cross section, the extracted constant can also be computed with the corresponding analytic N\(^3\)LO results. Using the {\tt n3loxs} implementation~\cite{Duhr:2019kwi,Baglio:2022wzu}, we isolate the contributions from the \(gg\) and \(q\bar q\) channels at \(\order{\as^2}\), and from the \(gg\), \(qg\), and \(q\bar q\) channels at \(\order{\as^3}\). This comparison provides a stringent validation of our framework at \(\order{\as^3}\) and demonstrates the reliability of the estimated uncertainty of the fit procedure. In particular, the mass-fitting procedure determines the massless constant with an accuracy of approximately one percent of the constant itself, corresponding to a few per mille of the total cross section. The fully inclusive mass fit is shown in the left plot of~\cref{fig:alphas3const}, which illustrates the agreement between the fitted constant and the massless N\(^3\)LO result. The other plots of~\cref{fig:alphas3const} show the extraction of the constant in the small-$m_Q$ limit when a cut on the Higgs transverse momentum is applied, where only a part of the full logarithmic subtraction of~\cref{eq:L3} is non-vanishing.

At the differential level, we apply the mass-fit procedure bin by bin, as for the integrated cross sections, to extract the massless constant. This allows us to determine a contribution that would otherwise require a fully differential N\(^3\)LO calculation of \(Q\bar Q\to H\). In this framework, the logarithmic subtraction can be interpreted as a collinear subtraction/slicing procedure that renders the relevant cross sections finite in the massless limit. The one- and two-loop operator matrix elements (OMEs) provide the corresponding analytic counterterms, enabling the extraction of the N\(^3\)LO differential cross sections associated with purely collinear contributions, which are free of soft singularities.

We apply the mass-fitting procedure bin by bin to differential distributions as well. For the transverse-momentum and rapidity spectra of the Higgs boson, the fits agree bin by bin with the hypothesis of a constant approached in the small-mass limit, and we extract in each bin the constant contribution. This constant corresponds to the non-$Q$-initiated N$^3$LO contribution in the massless scheme, which is a novel result, since differential N$^3$LO predictions for this process are not available. This contribution is then used in~\cref{sec:bbhphenoalphas3} to isolate the power corrections differentially.

In appendix~\ref{app:Inclusive} we show a comparison with previous implementations for the total integrated cross section, where we highlight differences with respect to their logarithmic subtractions. 
\section{$b\bar{b}H$ in a GMVFNS}\label{sec:bbh}

With knowledge of the constant term for differential distributions, we are in a position to assess the numerical impact of power corrections at the physical quark mass. 
In this section, we present phenomenological results for $b\bar b H$ production in the GMVFNS of~\cref{eq:GMVFNS}, with power corrections isolated at the physical bottom-quark mass using the constant from the previous section. In particular, we consider differential NNLO 5FS predictions, supplemented by first- and second-order power corrections, and extend the massless prediction to N$^3$LO for total inclusive cross section.

We begin with an analysis of the integrated cross sections, followed by a study of differential distributions. All results are presented at the central scale $\muR=\muF=\mh/2$, which is also used for the Yukawa coupling, with the 5FS inputs specified in~\cref{sec:setup}. Uncertainties on the 5FS predictions and the first-order power corrections are estimated through the usual 7-point scale variation, with the renormalisation scales of the strong and Yukawa couplings varied simultaneously, following the recommendations of~\citere{Biello:2025ksu}. The extraction of the second-order power corrections, i.e. those at $n=3$, is computationally demanding as it requires the differential isolation of the constant term. We therefore provide these results only at the central scale.

\subsection{Integrated results}\label{sec:integratedres}
\Cref{tab:bbhxsec} collects the integrated results for the total cross section and for the cross section with a transverse-momentum selection of $\ptH>20$ GeV. 
At inclusive level, power corrections are positive, roughly $1\%$ of the NNLO prediction and $2\%$ of the massive LO prediction (not shown). The sign of power corrections changes in the fiducial regions with transverse-momentum cuts. The positive mass effect is therefore entirely confined to the low transverse-momentum region. The scale dependence is strong in the power corrections at $\mathcal{O}(\alpha_s^2)$, 
which mirrors the scale uncertainties of the massive LO calculation
used to extract them. Because the power corrections are at the percent level of the massless
prediction, this uncertainty has a small impact on the GMVFNS results.

The $\mathcal{O}(\alpha_s^3)$ power corrections are similar in size to those at the previous order, both at inclusive level and with a transverse-momentum cut. For our best prediction (GMVFNS$^{(3,3)}$) the power corrections induce a $+1.2\%$ shift in the inclusive N$^3$LO cross section. The uncertainty associated with the fit used to extract the constant term is negligible compared with the perturbative scale uncertainty of the N$^3$LO result.

\begin{table}[t]
\begin{center}
\renewcommand{\arraystretch}{1.7}
\setlength{\tabcolsep}{3pt}   \begin{tabular}{ |l|c|c| }
\cline{2-3}
\multicolumn{1}{c|}{}
  & \multicolumn{2}{c|}{$\sigma^{\bbH}(\sqrt{s}=13.6\,\text{TeV})$ [in pb]} \\
\cline{2-3}
\multicolumn{1}{c|}{}
  & inclusive
& $\ptH>20$\,GeV \\
\hline
ZMVFNS (NNLO)
  & $0.5341(5)^{+5.02\%}_{-8.54\%}$
& $0.3402(5)^{+8.15\%}_{-10.50\%}$ \\
\hline
ZMVFNS (N$^3$LO)
  & $0.4981(5)^{+3.93\%}_{-3.24\%}$
& \textemdash \\
\hline
$\sigma_{\rm PC}^{(2)}$
  & $0.00395(17)^{+44.53\%}_{-24.18\%}$
& $-0.00323(2)^{+28.28\%}_{-45.49\%}$ \\
\hline
$\sigma_{\rm PC}^{(2)}+\sigma_{\rm PC}^{(3)}$
  & $0.00617(12)$
& $-0.0066(16)$ \\
\hline
GMVFNS$^{(2,2)}$
  & $0.5381(6)^{+5.31\%}_{-8.65\%}$
& $0.3370(5)^{+8.50\%}_{-11.04\%}$ \\
\hline
GMVFNS$^{(2,3)}$
  & $0.5403(5)$
& $0.3336(16)$ \\
\hline
GMVFNS$^{(3,2)}$
  & $0.5020(6)^{+4.24\%}_{-3.41\%}$
& \textemdash \\
\hline
GMVFNS$^{(3,3)}$
  & $0.5043(5)$
& \textemdash \\
\hline
\end{tabular}
\vspace{0.5cm}
\caption{\label{tab:bbhxsec} GMVFNS predictions for $b\bar{b}H$ production at $13.6$ TeV, with the central scale set to \(\mu=m_H/2\) and the 7-point scale variation shown where available. The notation for the power-correction cross sections and the GMVFNS predictions is defined in~\cref{eq:PC,eq:GMVFNS}. The uncertainty in parentheses denotes the statistical uncertainty on the last digit given, while the uncertainty in per cent is obtained from a 7-point scale envelope.}
\end{center}
\end{table}

\subsection{Power corrections in differential distributions at $\mathcal{O}(\alpha_s^2)$}\label{sec:bbhphenoalphas2}
\begin{figure}[h!]
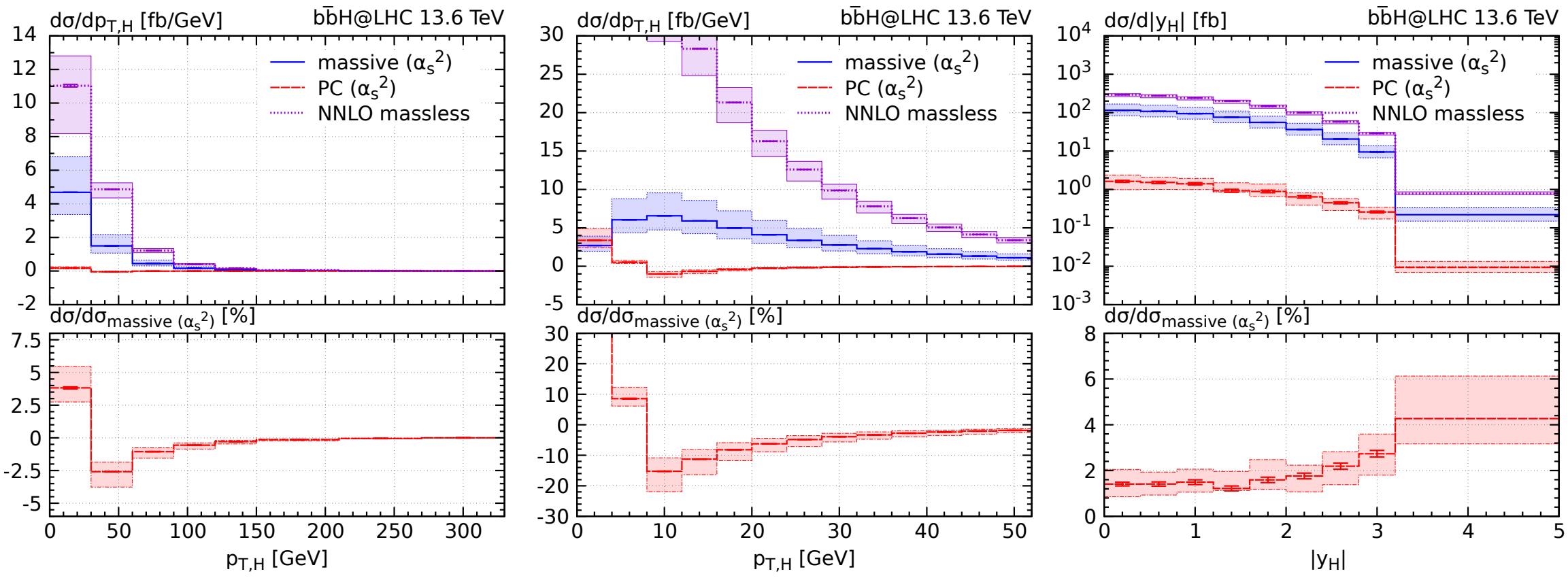

\begin{center}
\hspace*{-1ex}\includegraphics[width=0.35\textwidth, page=8]{plots/alphas2-PC.pdf}\hspace*{-1ex}\includegraphics[width=0.35\textwidth, page=10]{plots/alphas2-PC.pdf}\hspace*{-1ex}\includegraphics[width=0.35\textwidth, page=12]{plots/alphas2-PC.pdf}
\vspace*{1ex}
\caption{Power corrections in the bottom-quark mass for the transverse momentum in the full range (left) and low-value region (central) and the absolute rapidity (right) of the Higgs boson without selection cuts. The plots contain the central predictions from the LO 4FS (solid, blue) and NNLO 5FS (dotted, violet) calculations, together with the first-order power corrections (dashed, red), with bands showing 7-point scale variations.}
\label{fig:bbha2higgs}
\end{center}
\end{figure}

In~\cref{fig:bbha2higgs} we present the $\mathcal{O}(\alpha_s^2)$ power corrections at differential level for the Higgs-boson transverse-momentum and rapidity spectra. We start with the transverse-momentum spectrum: as expected, power corrections vanish at large transverse momenta, where the hard scale becomes much larger than the bottom-quark mass, while they are relevant only at small and intermediate $\ptH$. The power corrections are singular in the soft region, which can be easily understood from the quasi-collinear limit of the massive matrix elements. When
a heavy quark is emitted at small angle from an incoming gluon, with transverse momentum $k_T$ and momentum fraction $z$, the massive cross section factorises as
\begin{equation}
\label{eq:qcsplit}
\D\sigma_M \;\sim\; \D z\,\D k_T^2\;\frac{P_{qg}(z)\,k_T^2+T_R\,m_Q^2}{\big(k_T^2+m_Q^2\big)^2}\;\otimes\;\D\hat\sigma_{Qg}\,,
\end{equation}
where $P_{qg}(z)$ is the standard splitting function for massless quarks. The cumulative cross section below a given $\ptH$ then behaves as
\begin{align}
    \int_0^{\ptH} \D\sigma_M
    &\sim \frac{2}{3}T_R \,\ln\frac{\ptH^2+m_Q^2}{m_Q^2}+\frac{T_R}{3}\frac{\ptH^2}{\ptH^2+m_Q^2}\\
    &\sim \frac{2}{3}T_R\ln\frac{\ptH^2}{m_Q^2}
    +\frac{T_R}{3}+\frac{T_R}{3}\frac{m_Q^2}{\ptH^2}+\mathcal{O}\left(\frac{m_Q^4}{\ptH^4}\right)\,,
\end{align}
where in the second step we have expanded in the small-mass limit. The power corrections therefore grow as $\ptH$ decreases. This behaviour is an artefact of the small-mass expansion, which is not valid when performed in the presence of a
soft scale $\ptH$ of the same order as the bottom-quark mass: the full massive prediction remains physical, while the singular behaviour appears separately in the massless contribution and in the isolated power corrections. The small-$\ptH$ behaviour can also be understood
from the SCET analysis of massive-quark effects in
\citere{Pietrulewicz:2017gxc}, with a recent study also in~\citere{vonKuk:2026irm}. At leading power in $\ptH/\mh$, the massive
$gg$ contribution is the convolution of two massive beam functions and is
regular in the soft limit, whereas the massless contribution and the
logarithmic subtraction, which correspond to its expansion for $m_Q\ll\ptH$,
are singular as $1/\ptH^2$. The power corrections in the heavy-quark mass,
being the difference between the two, are therefore themselves singular for
$\ptH\lesssim m_Q$. 
We note however that in this region the full massive calculation is indispensable, given that the validity of the small-mass expansion used to define the massless scheme breaks down.
In the high transverse-momentum region, we observe negative power corrections that gradually decrease. The rapidity distribution shows a flat power correction for $|\yH|<2.4$, while the mild increase at large rapidities is related to the behaviour of the massless constant observed in~\cref{fig:a2const}.

\begin{figure}[h!]
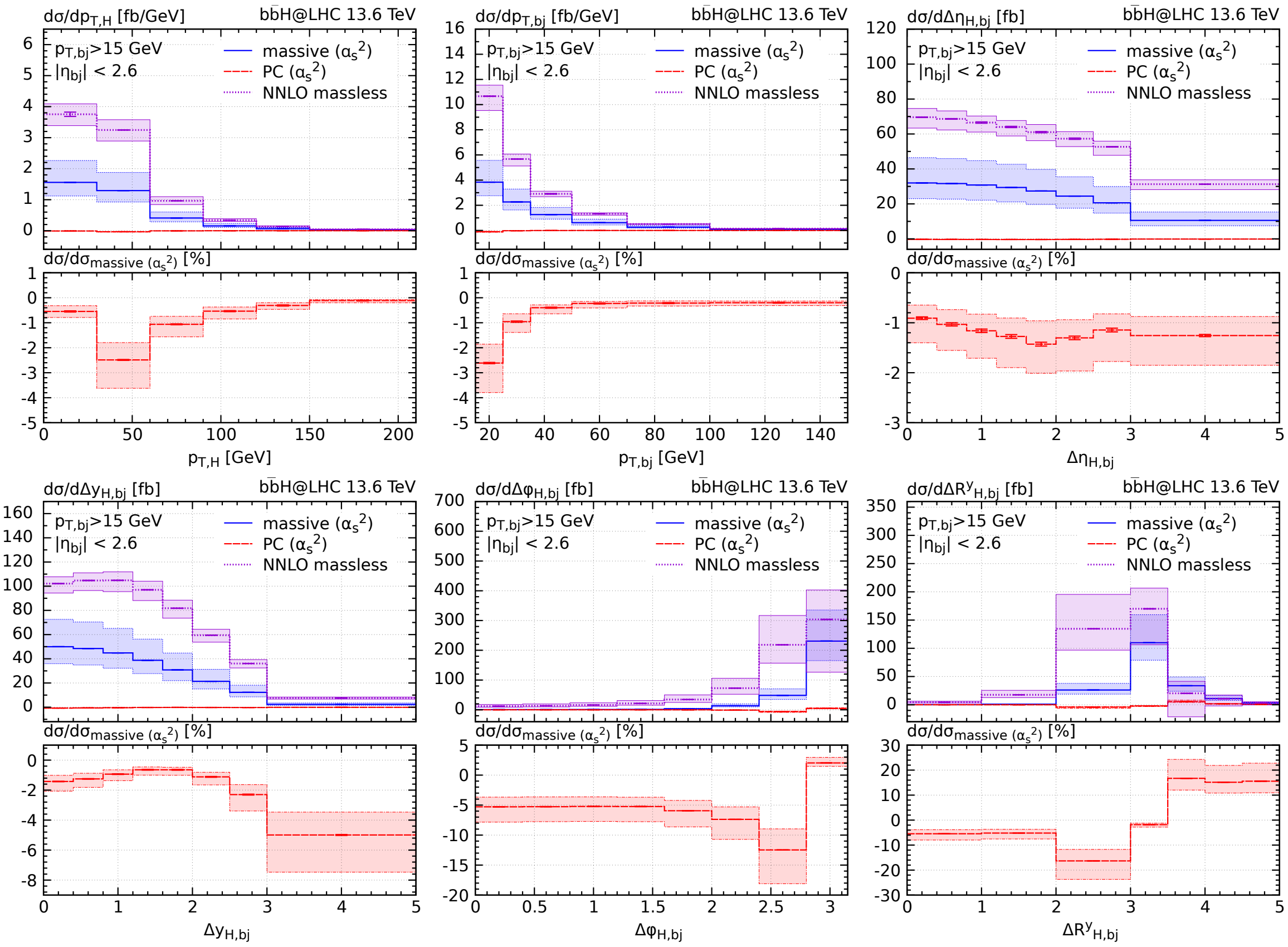

\begin{center}
\hspace*{-1ex}\includegraphics[width=0.35\textwidth, page=7]{plots/alphas2-PC}\hspace*{-1ex}\includegraphics[width=0.35\textwidth, page=9]{plots/alphas2-PC}\hspace*{-1ex}\includegraphics[width=0.35\textwidth, page=3]{plots/alphas2-PC}\\
\hspace*{-1ex}\includegraphics[width=0.35\textwidth, page=5]{plots/alphas2-PC}\hspace*{-1ex}\includegraphics[width=0.35\textwidth, page=4]{plots/alphas2-PC}\hspace*{-1ex}\includegraphics[width=0.35\textwidth, page=2]{plots/alphas2-PC}\\
\vspace*{1ex}
\caption{Power corrections with jet flavour defined according to~\citere{Caola:2023wpj}, compared against the massive (solid, blue) and massless (dotted, violet) predictions. The first row shows the transverse momenta of the Higgs boson and the leading $b$-jet, and the difference in pseudorapidity between the scalar boson and the leading jet. The second row describes the difference in rapidity and azimuthal angle  between the Higgs boson and the leading flavoured jet, and their separation in the rapidity-azimuthal plane. The bands represent the
7-point scale variation.}
\label{fig:bjets}
\end{center}
\end{figure}

\Cref{fig:bjets} presents the power corrections in the fiducial region defined by requiring at least one $b$-jet with $p_{T,b}>15$ GeV and $|\eta_b|<2.6$. We consider the transverse momenta of the Higgs boson and of the leading $b$-jet, as well as the differences in pseudorapidity ($\Delta\eta$), rapidity ($\Delta y$), and azimuthal angle ($\Delta\phi$), and the angular separation $\Delta R^{y}=\sqrt{(\Delta y)^2+(\Delta\phi)^2}$. We identify the flavour of jets in an IR-safe way using the Interleaved Flavour Neutralisation (IFN) algorithm~\cite{Caola:2023wpj}. The power corrections are negative for all observables considered, except when the azimuthal-angle difference approaches $\pi$. The $b$-jet requirement removes the low-$\ptH$ region responsible for the positive power corrections observed at the inclusive level. As a result, the corrections are predominantly negative and decrease in magnitude at large transverse momenta of both the Higgs boson and the leading $b$-jet. The pseudorapidity difference exhibits nearly flat power corrections of about $1\%$ relative to the full massive calculation, while the rapidity difference shows a more pronounced shape dependence. For the azimuthal-angle difference, we observe approximately flat negative power corrections when the Higgs boson and the $b$-jet become collinear, amounting to about $5\%$ of the massive contribution. The strong shape dependence observed in the rapidity difference is also reflected in the $\Delta R^y_{H,bj}$ distribution, which exhibits the largest relative power corrections among the observables considered, reaching up to $20\%$ of the massive prediction at large $\Delta R^y_{H,bj}$.

\subsection{Power corrections in differential distributions at $\mathcal{O}(\alpha_s^3)$}\label{sec:bbhphenoalphas3}

\begin{figure}[t!]
\begin{center}
\hspace*{-1ex}\includegraphics[width=0.45\textwidth]{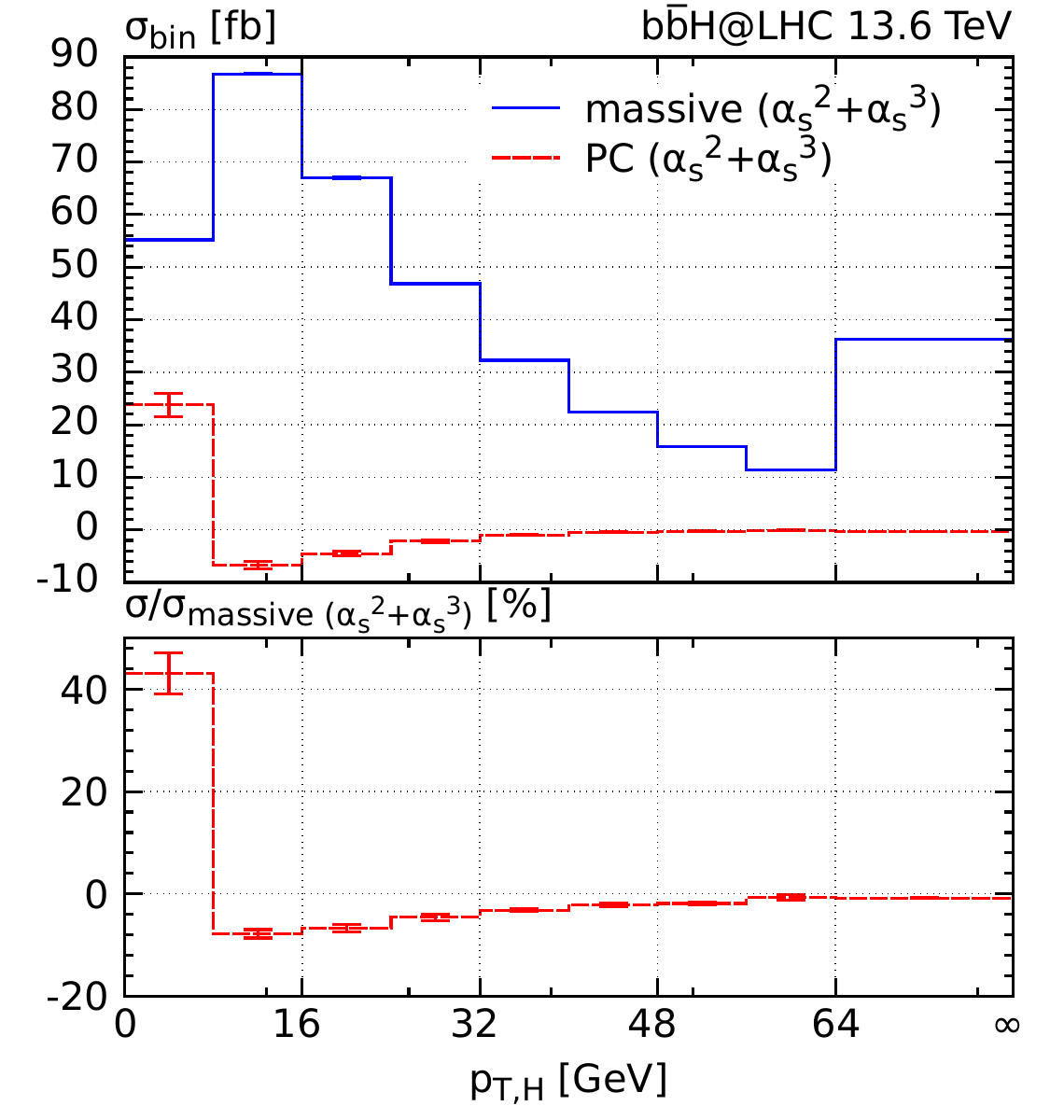}\hspace*{-1ex}\includegraphics[width=0.45\textwidth]{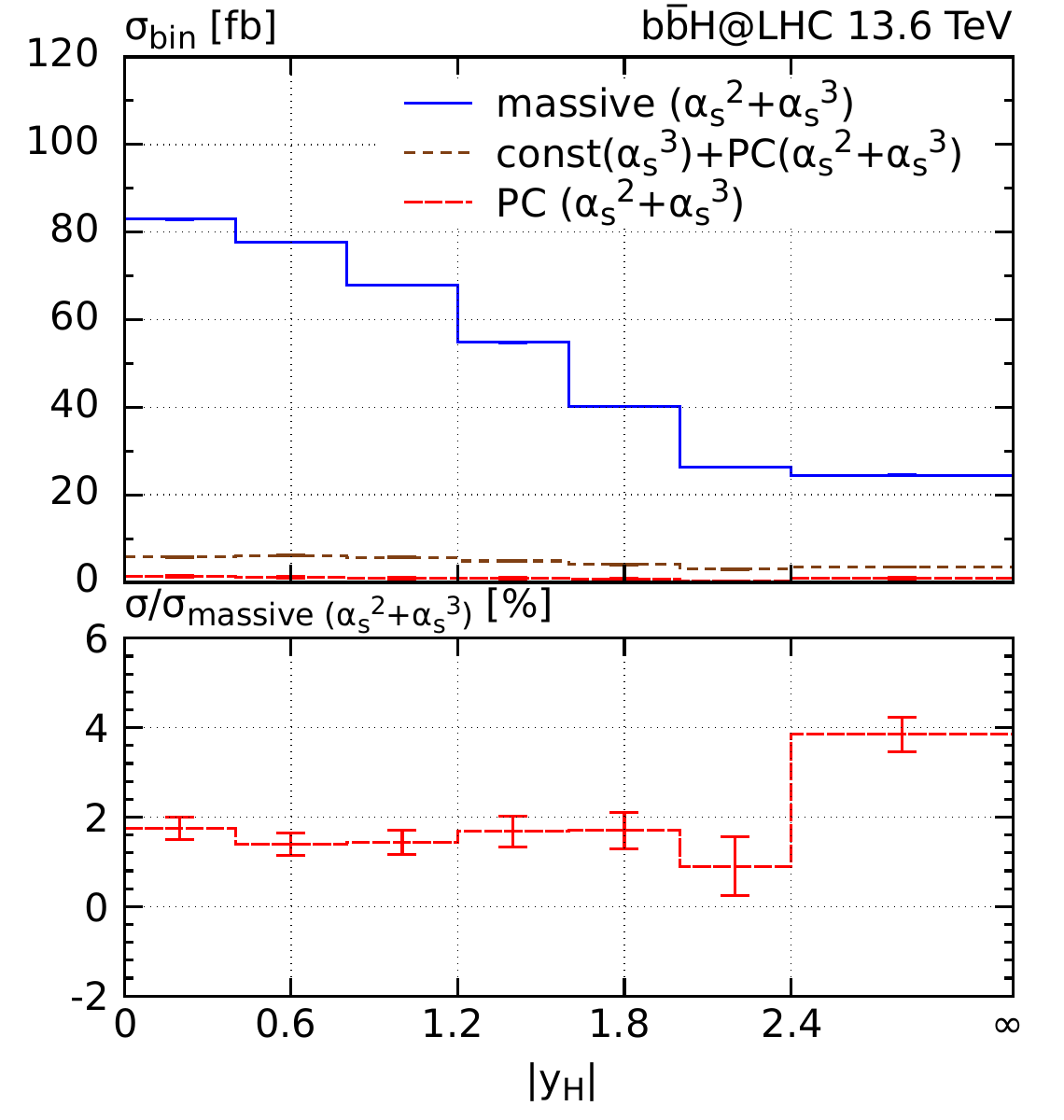}\hspace*{-1ex}\vspace*{1ex}
\caption{The figure shows the Higgs-boson transverse-momentum and absolute-rapidity distributions with massive NLO (solid, blue) and power corrections at third order in the strong coupling (long-dashed, red). In the right plot, we show the sum of the non-$Q$-induced N$^3$LO distribution and the power corrections (dashed, brown): it can be added to massless NNLO differential results without overlap.}
\label{fig:alphas3}
\end{center}
\end{figure}

We have isolated the power corrections for differential Higgs observables at NLO. \Cref{fig:alphas3} shows the power corrections in the Higgs transverse-momentum and rapidity spectra. The power corrections are isolated as in the inclusive case: the constant
is extracted from the small-mass limit of the difference between the massive and logarithmic
terms, whose numerical stability is delicate, through the fit procedure, bin by bin. The uncertainty quoted in the plots is a combination of Monte Carlo errors, propagated with their correlations along the mass scan, and the extrapolation systematics as discussed in~\cref{sec:extalphas3}. We report the result up to $\mathcal{O}(\alpha_s^3)$ over the complete spectrum of each observable, which allows us to validate the inclusive result by comparing the sum over all bins with the corresponding result obtained without binning in~\cref{sec:integratedres}.

The $\mathcal{O}(\alpha_s^3)$ power corrections (long-dashed, red line) reproduce the pattern found at the previous order. In the first plot of~\cref{fig:alphas3}, the power corrections are negative except for the first bin, $\ptH<8$ GeV, with the expected vanishing trend in the high-energy tail. The power corrections, compared in this plot with the massive prediction (solid, blue line), can be directly added to a differential massless prediction at N$^3$LO for Higgs-boson production, or equivalently to an NNLO prediction for Higgs+jet production for finite $\ptH$.

For the rapidity distribution, the $\mathcal{O}(\alpha_s^3)$ power corrections exhibit a nearly flat behaviour in the finite rapidity range considered, $|\yH|<2.4$, and amount to slightly less than $+2\%$ of the NLO massive prediction. We also present the difference between the massive prediction and its logarithmic terms, evaluated at the physical bottom-quark mass, without the $\mathcal{O}(\alpha_s^2)$ constant (dashed, brown line). Besides the power corrections, this difference contains the constant term, which represents a genuine contribution that will be included in a differential N$^3$LO calculation of $b\bar b\to H$. We stress that this contribution captures only the non-$Q$-induced part of the N$^3$LO correction, while the $Q$-induced channel requires a dedicated third-order calculation. When combining with an N$^3$LO-accurate massless prediction, only the power corrections should therefore be added, in order to avoid double counting the constant term. However, the rapidity spectrum is currently known only through NNLO in the massless scheme, therefore we can supplement it with both the $\mathcal{O}(\alpha_s^3)$ constant and the power corrections at $\mathcal{O}(\alpha_s^2)$ and $\mathcal{O}(\alpha_s^3)$. Extracting the constant together with power corrections is computationally less expensive than isolating the two contributions separately, since one does not require the numerically challenging small-mass fit at $\mathcal{O}(\alpha_s^3)$. Once N$^3$LO corrections in the massless scheme become available at differential level, only power corrections should be added to avoid overlap.

In conclusion, as observed for the inclusive cross section, power corrections provide a positive, percent-level contribution also at differential level in the Higgs-boson rapidity spectrum. In contrast, they become negative and reach the few-percent level once the Higgs boson is required to carry a finite transverse momentum.
 
\section{Full calculation with $y_b y_t$ interference contribution}\label{sec:ybyt}
Top-quark Yukawa effects in $b\bar{b}H$ production appear at $\mathcal{O}(\alpha_s^3)$ through the interference of Born amplitudes with one-loop corrections involving a top-quark loop that radiates the Higgs boson. The $y_b y_t$ contribution, suppressed by the bottom-quark mass but enhanced by the top-quark Yukawa coupling, is a gauge-invariant power-correction contribution present in the 4FS and absent for chirality reasons in the 5FS.\footnote{The $y_b y_t$ contribution is known in the literature also at $\mathcal{O}(\alpha_s^4)$ at fixed order in the heavy-top limit and matched to parton showers \cite{Deutschmann:2018avk,Manzoni:2023qaf}.} It is independent of the $y_b^2$ component, for which we isolated the power corrections from the 4FS–5FS overlap.
This contribution originates essentially from the interference between the standard  $y_b$-induced $b\bar{b}H$ process and the loop-induced gluon fusion process with a bottom-quark pair radiated.

For our numerical calculation, we renormalise the top-quark Yukawa coupling in the on-shell scheme, with a top-quark mass of $m_t=172.5$ GeV. The strong and bottom-quark Yukawa couplings are instead evolved in the $\overline{\text{MS}}$ scheme as before and varied in a correlated way, with their scale dependence included through the usual 7-point scale variation, which also accounts for factorisation-scale variations.

\begin{table}[t]
\begin{center}
\renewcommand{\arraystretch}{1.7}
\setlength{\tabcolsep}{3pt}   \begin{tabular}{ |l|c|c| }
\cline{2-3}
\multicolumn{1}{c|}{}
  & $\sigma^{\bbH}(\sqrt{s}=13.6\,\text{TeV})$ [in pb]
  & ratio to massive \\
\hline
massive ($\alpha_s^2+\alpha_s^3$, $y_b^2+y_b y_t$)
  & $0.3459(1)$
  & $100\%$ \\
  \hline
interference ($\alpha_s^3$, $y_b y_t$)
  & $-0.02836(2)^{+32.94\%}_{-54.27\%}$
  & $-8.20(1)\%$ \\
\hline
power corrections ($\alpha_s^2+\alpha_s^3$, $y_b^2$)
  & $0.00617(12)$
  & $1.78(3)\%$ \\
\hline
\end{tabular}
\vspace{0.5cm}
\caption{\label{tab:ybyt} Inclusive cross sections for the massive prediction, the $y_b y_t$ interference contribution and the $y_b^2$ power corrections, together with their ratios to the massive prediction. The number in parentheses denotes the statistical uncertainty on the last digit, while the uncertainty in per cent is obtained from a 7-point scale envelope for the $y_by_t$ contribution.}
\end{center}
\end{table}

\begin{figure}[t!]
\begin{center}
\hspace*{-1ex}\includegraphics[width=0.45\textwidth]{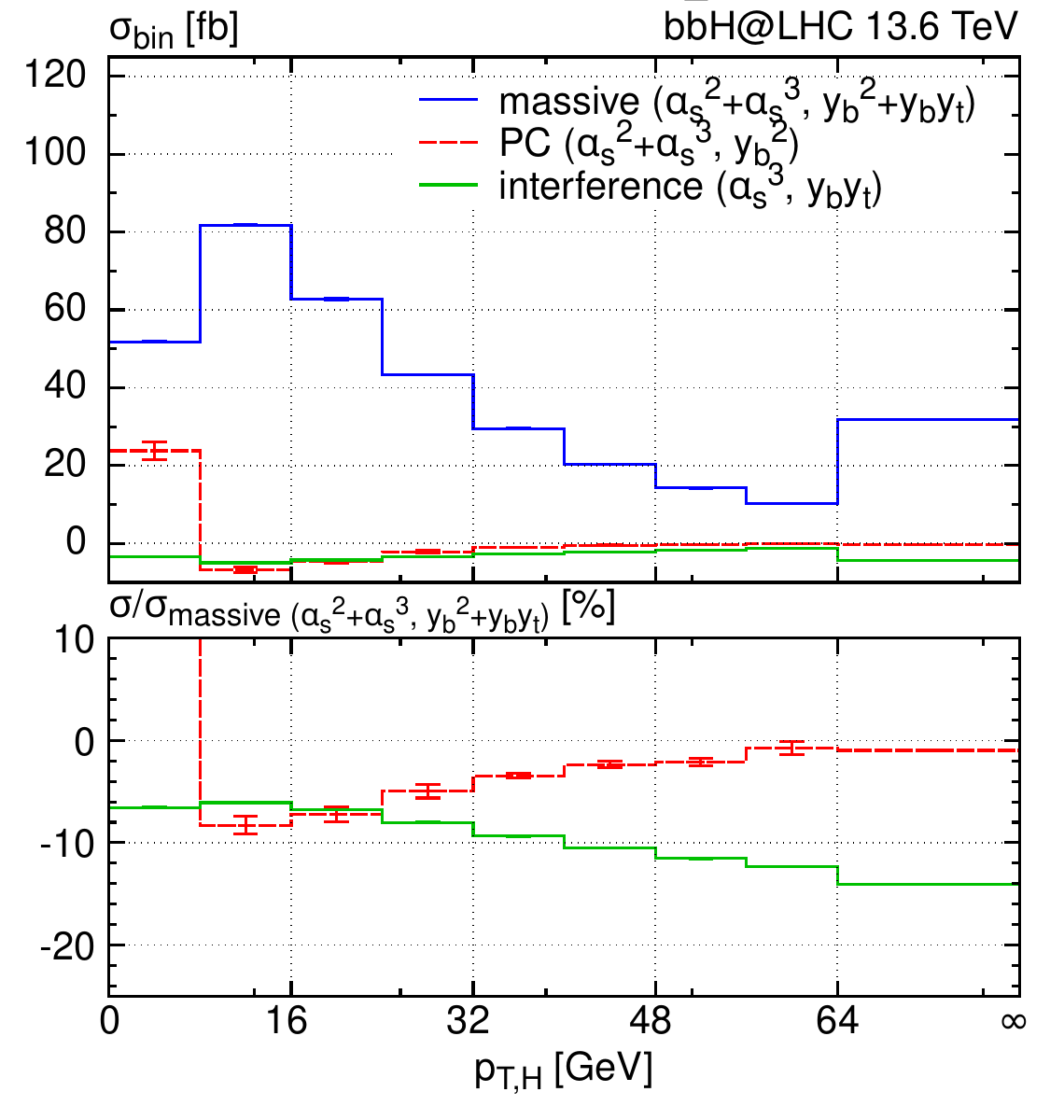}\hspace*{-1ex}\includegraphics[width=0.45\textwidth]{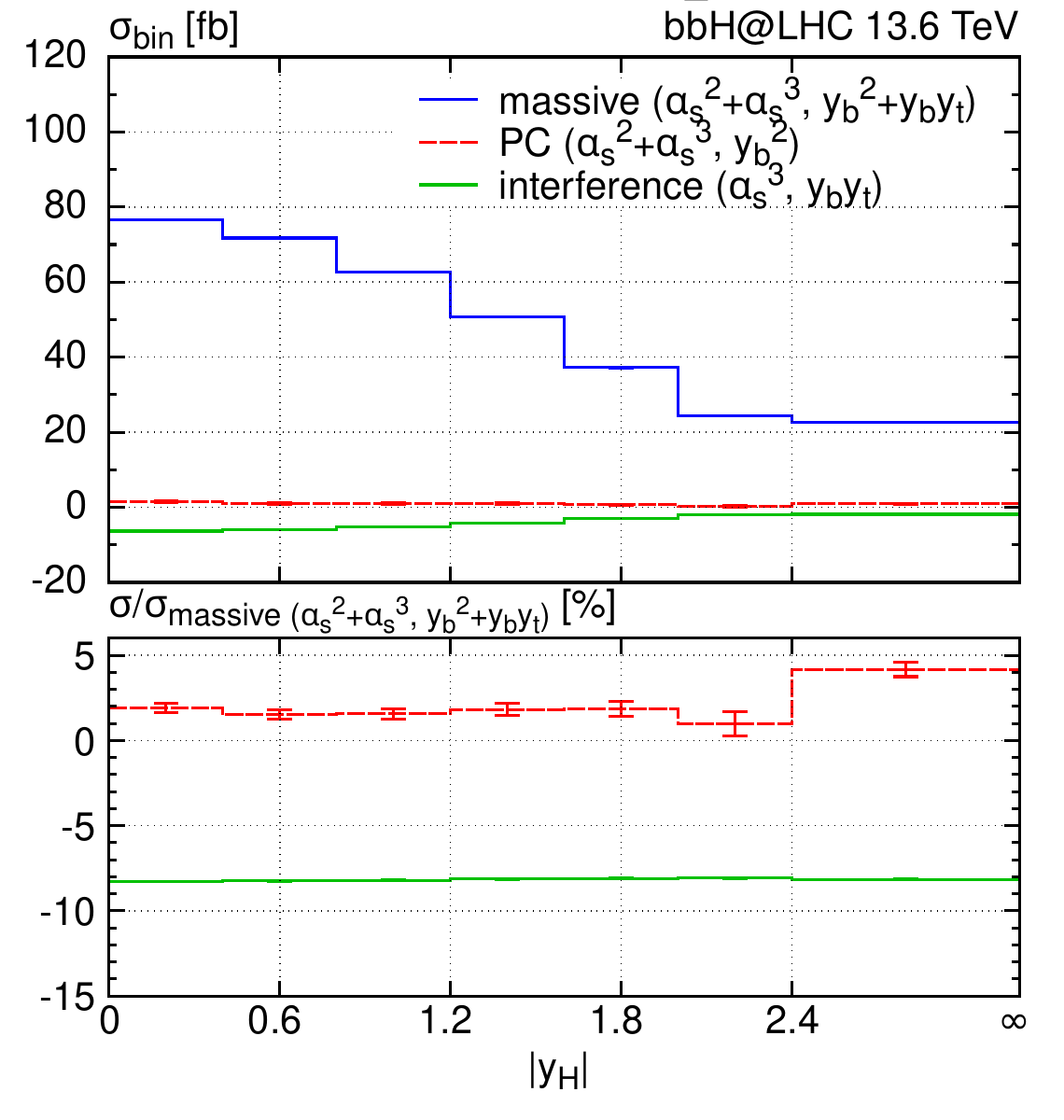}\hspace*{-1ex}\vspace*{1ex}
\caption{Impact of the $y_b y_t$ interference contribution at $\mathcal{O}(\alpha_s^3)$ (solid, green) for the Higgs transverse-momentum and rapidity distributions, together with the massive prediction (solid, blue) and the power corrections proportional to $y_b^2$ (dashed, red).}
\label{fig:ybyt}
\end{center}
\end{figure}

In~\cref{tab:ybyt}, we show the fully inclusive cross section of the NLO 4FS calculation, together with the power corrections separated into the $y_b^2$ and $y_b y_t$ components. The interference term yields a negative correction of approximately $8\%$ of the full massive prediction, compared with the positive $\sim2\%$ effect of the NLO $y_b^2$ power corrections isolated in the previous section. Including the $y_b y_t$ contribution in the mass scan would have complicated the numerical isolation of the NLO power corrections in $y_b^2$ via the small-mass limit, due to its sizeable numerical impact.\footnote{For this reason, we did not include it in the analysis of~\cref{sec:bbh} and instead add it here as a separate contribution.} In~\cref{fig:ybyt} we show the impact of the $y_b y_t$  contribution for differential observables, in particular for the transverse momentum and rapidity of the Higgs boson. We observe an enhancement of the interference effects, which can reach up to $-15\%$ of the massive prediction in the tail of the transverse-momentum distribution, with an opposite behaviour compared to the $y_b^2$ genuine power corrections that vanish in the high-energy limit. On the other hand, the interference terms have a negative and flat impact on the rapidity spectrum.

Starting from~\cref{eq:GMVFNS}, we define the GMVFNS prediction for $b\bar{b}H$ production as follows,
\begin{align}
    \D \sigma_{\rm GMVFNS}^{[b\bar bH](m,n)+y_by_t}=\D \sigma_{\rm GMVFNS}^{[b\bar bH](m,n),y_b^2}+\D\sigma_{{\rm PC}}^{(3),y_b y_t}(m_b)\,,\label{eq:GMVFNSybyt}
\end{align}
with our best GMVFNS prediction for the inclusive cross section corresponding to $(m,n)=(3,3)$ and for differential predictions as $(m,n)=(2,3)$. The scale uncertainty of our best prediction combines the 7-point envelope of the NNLO 5FS prediction and the $y_b y_t$ contribution, both evaluated directly at the corresponding scales, with an approximate conservative variation of the $y_b^2$ NLO power corrections. The latter are evaluated at the central scale $\mu_0=m_H/2$ and varied at different scale factors using the relative scale dependence of the $\mathcal{O}(\alpha_s^2)$ power corrections. This prescription provides a conservative estimate while avoiding the computationally expensive recomputation of the $\mathcal{O}(\alpha_s^3)$ power corrections at different scales.

\begin{figure}[t!]
\begin{center}
\hspace*{-1ex}\includegraphics[width=0.45\textwidth, page=1]{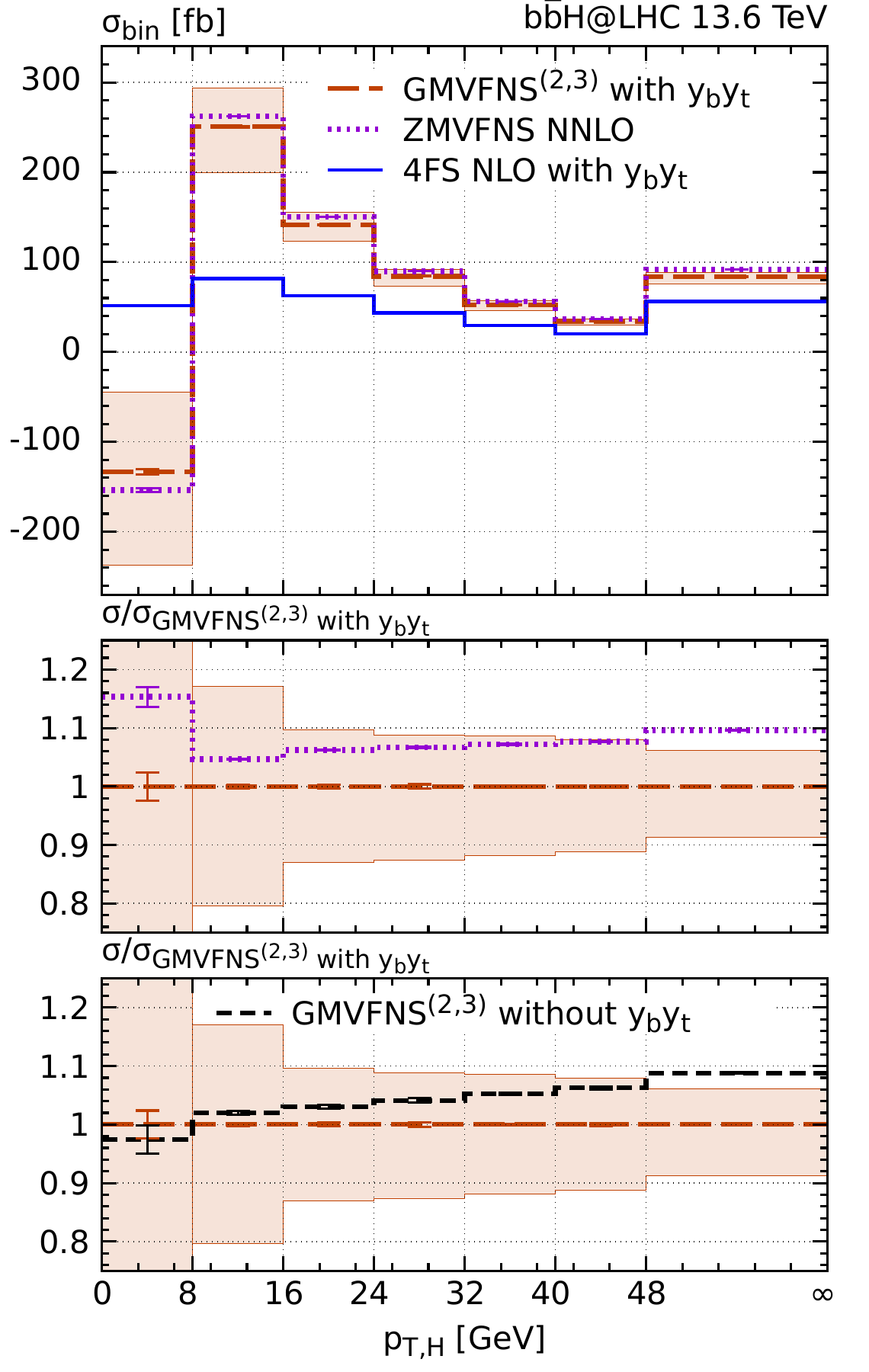}\hspace*{-1ex}\includegraphics[width=0.45\textwidth, page=2]{plots/gmvfns-cmp-ybyt.pdf}\hspace*{-1ex}\vspace*{1ex}
\caption{The figure shows our best GMVFNS prediction (long-dashed, red) for differential Higgs-boson observables, as defined in~\cref{eq:GMVFNSybyt}. The scale uncertainty is estimated from a conservative envelope combining the NNLO 5FS (dotted, pink) and $y_b y_t$ scale variations with the $\mathcal{O}(\alpha_s^2)$ scale variation applied to the $\mathcal{O}(\alpha_s^3 y_b^2)$ power corrections. The upper ratio panel shows the comparison between the ZMVFNS and GMVFNS cross sections, while the lower ratio panel shows the impact of the interference term on the final prediction. }
\label{fig:gmvfnscmpybyt}
\end{center}
\end{figure}

In~\cref{fig:gmvfnscmpybyt} we show the Higgs transverse momentum and rapidity distributions, comparing our complete GMVFNS$^{(2,3)}$ predictions with $y_b y_t$ contributions (red, long-dashed curve) to the 5FS NNLO (pink, dotted curve) and 4FS NLO (blue, solid curve) results. The ratio panels show the effect of the complete power corrections, including  $y_b y_t$ contributions, with respect to the massless NNLO result, as well as the size of the $y_b y_t$ contributions to the power corrections.
We observe differences at the percent level between the complete GMVFNS$^{(2,3)}$ prediction and the massless one, reaching up to 10\% at large transverse momenta. In particular, the complete power corrections at $\mathcal{O}(\alpha_s^3)$ reduce the cross section in the considered distributions. For the transverse-momentum spectrum both the $y_b^2$ and the $y_b y_t$ power corrections are negative.
Most of the observed effect, especially in the high-transverse-momentum region, is driven by the $y_b y_t$ contribution, while the contribution from $y_b^2$ is more  pronounced at small transverse momenta, as observed before.
We further notice that the massless and combined predictions diverge at small transverse momenta. This region requires resummation of large logarithmic corrections in $\pt$ in the massless scheme, as discussed before, while the massive result provides a physical, finite prediction. It is indeed, crucial to keep the complete massive prediction at $\pt\lesssim m_b$, since the validity of the small-mass expansion breaks down, as noted before. How to achieve a consistent GMVFNS prediction, including the resummation of quasi collinear logarithms, in that region remains an open and important problem. This is beyond the scope of our fixed-order analysis and deferred to future work.

For the rapidity distribution the difference between massless and GMVFNS$^{(2,3)}$ prediction as well as the contribution from $y_b y_t$ terms is rather flat. Here, the $y_b^2$ and the $y_b y_t$ power corrections have opposite signs, leading to a cancellation between the positive $y_b^2$ and negative $y_b y_t$ power corrections, which  is more pronounced for $|\yH|>2.4$. Given the sizeable impact of the interference term in the final prediction, it is important to include its contribution in an accurate description of the $b\bar{b}H$ cross section and distributions. Moreover, since radiative corrections at $\mathcal{O}(\alpha_s^4)$ to these separately gauge-invariant contributions are substantial \cite{Deutschmann:2018avk} (about a factor of two), while $\mathcal{O}(\alpha_s^4)$ contributions to the $y_b^2$ component can be expected to be much smaller in comparison, the inclusion of those $y_b y_t$ corrections for state-of-the-art $b\bar{b}H$ predictions should be considered as well.
 
\section{Power corrections and GMVFNS predictions in $c\bar cH$ production}\label{sec:cch}

In this section, we discuss the power corrections at the charm pole mass, \(m_c=1.51\) GeV. We use the same setup as in the previous sections, but we leave out the partonic channels with bottom quarks. The massless predictions are computed in the five-flavour scheme (5FS), where the charm and bottom quarks are massless active partons.\footnote{One could have also considered the 4FS instead of the 5FS for massless $c\bar cH$ predictions. While both are viable options, our calculation as well as the \texttt{n3loxs} code for the massless predictions have been performed in the 5FS,  making it the simpler choice for us. Moreover, the 5FS has the advantage that, in principle, the bottom-quark PDFs resum large logarithms of $m_b$ in the $b\bar{b} \to c\bar{c}H$ channel, whose contribution to the $c\bar {c} H$ cross section is however small.} The massive predictions are computed in the three-flavour scheme (3FS), where the full charm-quark mass dependence is kept.

Compared to the bottom-quark case, the logarithmic subtraction accounts for a larger fraction of the massive cross sections. In particular, at $\mathcal{O}(\alpha_s^2)$ the logarithmic terms are $93.5\%$ of the massive cross section at the charm-quark mass and $82.0\%$ at the bottom-quark mass. Consequently, power corrections are smaller at the charm-quark mass, as expected from their power scaling. They are also more challenging to isolate due to the stronger numerical cancellation in \(\D\sigma_M-\D\sigma_L-\D\sigma_0\). For this reason, to assess the numerical impact of the power corrections, we discuss here only the first order, since the $\mathcal{O}(\alpha_s^3)$ term is dominated by the fit uncertainty. Although we do not present numerical results at $\mathcal{O}(\alpha_s^3 y_c^2)$, we have computed them and checked that the $\mathcal{O}(\alpha_s^3)$ corrections do not change qualitatively the assessment made here at $\mathcal{O}(\alpha_s^2)$, within the uncertainty of the fits. To obtain N$^3$LO predictions in the five-flavour scheme, we swap the charm- and bottom-quark PDFs in the \texttt{n3loxs} code and rescale the overall Yukawa coupling. Given the sizable impact of the interference contribution on the power corrections in $b\bar{b}H$ production, we include the corresponding first-order $y_c y_t$ interference entering at $\mathcal{O}(\alpha_s^3)$ also here.

\begin{table}[t]
\begin{center}
\renewcommand{\arraystretch}{1.7}
\setlength{\tabcolsep}{3pt}   \begin{tabular}{ |l|c|c|c| }
\cline{2-4}
\multicolumn{1}{c|}{}
  & \multicolumn{3}{c|}{$\sigma^{c\bar{c}H}(\sqrt{s}=13.6\,\text{TeV})$ [in fb]} \\
\cline{2-4}
\multicolumn{1}{c|}{}
  & inclusive
  & $\ptH>10$\,GeV
  & $\ptH>20$\,GeV \\
\hline
ZMVFNS (NNLO)
  & $84.78(4)^{+2.93\%}_{-4.49\%}$
  & $64.864(22)^{+5.00\%}_{-8.28\%}$
  & $34.082(11)^{+8.72\%}_{-10.08\%}$ \\
\hline
ZMVFNS (N$^3$LO)
  & $80.61(4)^{+2.27\%}_{-2.49\%}$
  & \textemdash
  & \textemdash \\
\hline
$\sigma_{\rm PC}^{(2)}$
  & $0.0429(13)^{+46.47\%}_{-27.62\%}$
  & $-0.1139(11)^{+28.53\%}_{-42.51\%}$
  & $-0.0291(6)^{+30.65\%}_{-44.17\%}$ \\
\hline
GMVFNS$^{(2,2)}$ without $y_cy_t$
  & $84.82(4)^{+2.92\%}_{-4.47\%}$
  & $64.750(22)^{+4.93\%}_{-8.24\%}$
  & $34.053(11)^{+8.70\%}_{-10.07\%}$ \\
  \hline
GMVFNS$^{(2,2)}$ with $y_cy_t$
  & $83.28(4)^{+3.79\%}_{-5.52\%}$
  & $62.94(3)^{+5.02\%}_{-7.58\%}$
  & $32.11(1)^{+6.03\%}_{-8.78\%}$ \\
\hline
GMVFNS$^{(3,2)}$ without $y_cy_t$
  & $80.65(4)^{+2.26\%}_{-2.46\%}$
  & \textemdash
  & \textemdash \\
\hline
GMVFNS$^{(3,2)}$ with $y_cy_t$
  & $79.11(4)^{+2.91\%}_{-3.54\%}$
  & \textemdash
  & \textemdash \\
\hline
\end{tabular}
\vspace{0.5cm}
\caption{\label{tab:xs_ccH} GMVFNS predictions for \(c\bar{c}H\) production at the integrated level for the fully inclusive cross section, and with a Higgs-boson transverse-momentum cut of $10$ and $20$ GeV. Where denoted, we include the $\mathcal{O}(\alpha_s^3 y_c y_t)$ power corrections from the interference contributions. The central scale is set to \(\mu=m_H/2\), and the uncertainties are obtained from the 7-point scale variation.}
\end{center}
\end{table}

\begin{figure}[t!]
\begin{center}
\hspace*{-1ex}\includegraphics[width=0.35\textwidth, page=1]{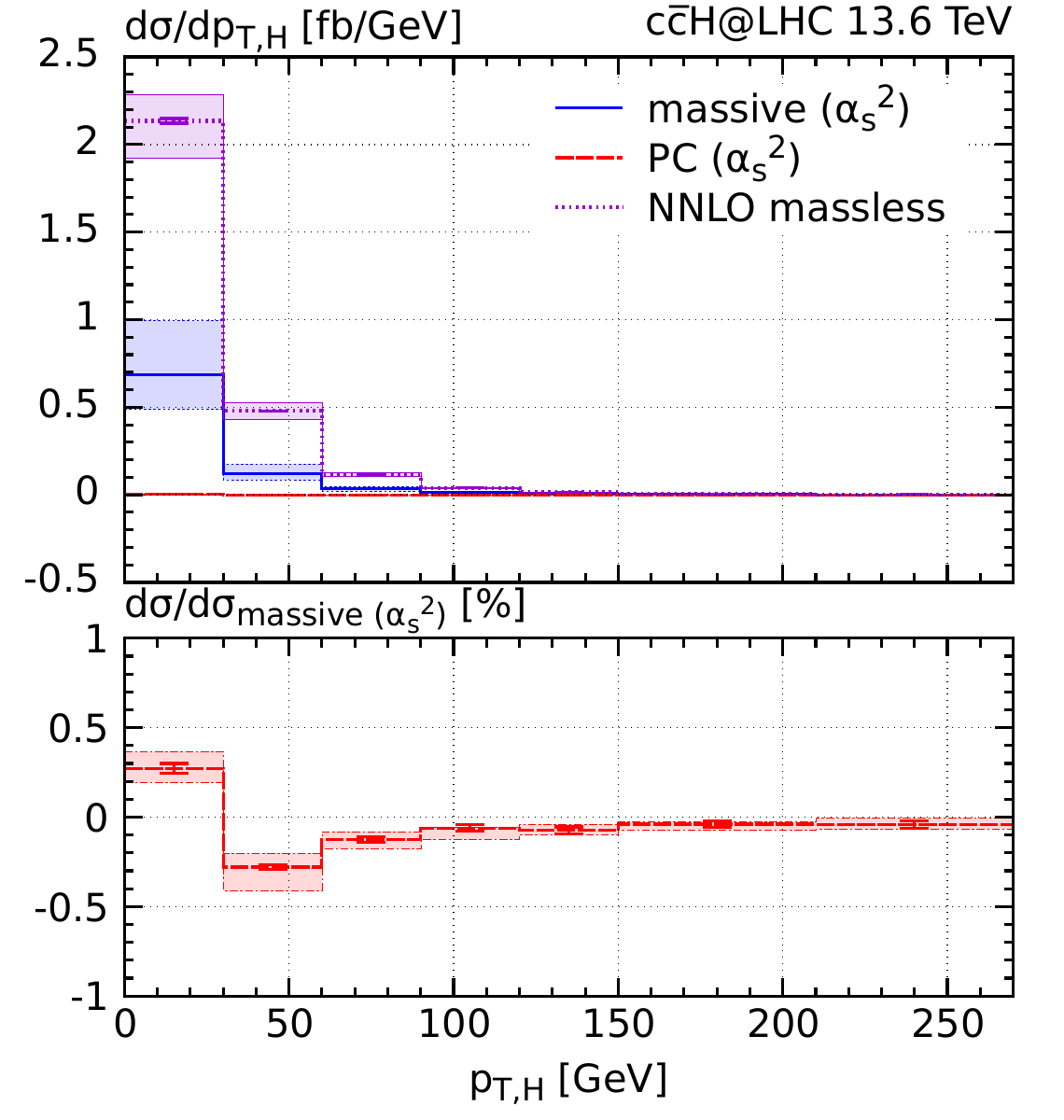}\hspace*{-1ex}\includegraphics[width=0.35\textwidth, page=2]{plots/alphas2-cch.pdf}\hspace*{-1ex}\includegraphics[width=0.35\textwidth, page=3]{plots/alphas2-cch.pdf}\\
\hspace*{-1ex}\includegraphics[width=0.35\textwidth, page=4]{plots/alphas2-cch.pdf}\hspace*{-1.5ex}
\includegraphics[width=0.35\textwidth, page=5]{plots/alphas2-cch.pdf}\hspace*{-1.5ex}
\includegraphics[width=0.35\textwidth, page=8]{plots/alphas2-cch.pdf}\\
\hspace*{-1ex}\includegraphics[width=0.35\textwidth, page=6]{plots/alphas2-cch.pdf}\hspace*{-1ex}\includegraphics[width=0.35\textwidth, page=7]{plots/alphas2-cch.pdf}\hspace*{-1ex}\includegraphics[width=0.35\textwidth, page=10]{plots/alphas2-cch.pdf}
\vspace*{1ex}
\caption{Power corrections in the charm-quark mass at $\mathcal{O}(\alpha_s^2)$ for inclusive Higgs-boson observables (first row) as in~\cref{fig:bbha2higgs}, and in the fiducial $c$-jet region (second and third rows) as in~\cref{fig:bjets}. The bands represent the 7-point scale variation.}
\label{fig:cchalphas2}
\end{center}
\end{figure}

Similarly to~\cref{eq:GMVFNSybyt} we define the GMVFNS prediction for $c\bar{c}H$ production as follows,
\begin{align}
    \D \sigma_{\rm GMVFNS}^{[c\bar cH](m,n)+y_cy_t}=\D \sigma_{\rm GMVFNS}^{[c\bar cH](m,n),y_c^2}+\D\sigma_{{\rm PC}}^{(3),y_c y_t}(m_c)\,.\label{eq:GMVFNSycyt}
\end{align}
\Cref{tab:xs_ccH} collects the integrated results of the GMVFNS predictions for $c\bar c H$ production. The pattern is similar to the bottom-quark case: the power corrections in $y_c^2$ are positive at inclusive level and change sign once a transverse-momentum cut is applied. On the other hand, their magnitude is much smaller at the charm-quark mass. The isolated charm-quark power corrections $\mathcal{O}(\alpha_s^2y_c^2)$ are roughly $0.05\%$ of the massless cross-section at fully-inclusive level, compared to the $\sim 1\%$ contribution in the bottom-quark case.  The massless scheme therefore provides a better approximation of the full $y_c^2$ calculation for the charm quark than for the bottom quark. Our results support, and lead us to recommend, the use of the massless scheme for the total inclusive cross section of the $y_c^2$ contribution to Higgs-boson production via charm-quark fusion. However, $y_c y_t$ interference contributions that are formally power corrections at third order in the strong coupling are enhanced by the top-quark Yukawa coupling. They change the total cross section by about $-1.8$\%, and their relative impact grows with the transverse momentum of the Higgs boson. We therefore recommend including them in $c\bar{c}H$ predictions and note that higher-order corrections to the $y_c y_t$ interference could be as important as for $b\bar{b}H$ production, while $y_c^2$ power corrections, even at higher orders, are expected to be negligible.

Moving to the analysis of differential distributions in \cref{fig:cchalphas2}, the impact of power corrections at the charm-quark mass is again smaller than in the bottom-quark case. However, unlike in the inclusive case, there are observables for which it can be worthwhile to include mass corrections in the $y_c^2$ channel. We first investigate in \cref{fig:cchalphas2} the same observables as presented in the bottom-quark case for the leading-order power corrections. In general, we observe similar shape effects of the \(\mathcal{O}(\alpha_s^2)\) power corrections, but with a smaller numerical impact relative to the massive prediction, as shown in the ratio plots of~\cref{fig:cchalphas2}. In particular, the power corrections in the Higgs transverse-momentum spectrum (first two plots) exhibit the expected singular enhancement at low \(\ptH\), for the same reasons discussed in the bottom-quark case in~\cref{sec:bbhphenoalphas2}.
We note however that in particular at small transverse momentum, where  $\pt$ is of the order of $m_c$, the full massive calculation becomes crucial, since the small-mass expansion used to define the massless scheme is used outside its validity range.
The rapidity spectrum (third plot) follows the inclusive pattern, with essentially flat power corrections whose impact is negligible, particularly when the scale variation is included. The second and third rows of~\cref{fig:cchalphas2} show observables in the fiducial region where a flavoured jet is identified using the IFN tagging approach~\cite{Caola:2023wpj}, subject to a minimum transverse momentum of \(15\) GeV and a pseudorapidity requirement of \(|\eta|<2.6\), similarly to the bottom-flavour case discussed in~\cref{fig:bjets}. In the fiducial region, the NNLO massless cross section amounts to $23.3^{+1.7}_{-2.2}$~fb, to be compared with $8.9$~fb for the massive $\mathcal{O}(\alpha_s^2)$ contribution, while the isolated power corrections integrate to $-0.013$~fb, i.e.\ $-0.14\%$ of the massive result, about one order of magnitude smaller than the $-1.3\%$ found for the bottom quark. We consider the same observables to illustrate the reduced numerical impact of power corrections at the charm-quark mass, while retaining shape effects similar to those observed in the bottom-quark scenario. Among the observables considered, the most sensitive to power corrections is the separation in the rapidity–angular plane, \(\Delta R^y_{H,cj}\), for which charm-mass effects can reach \(3\%\) of the massive prediction. As observed in the bottom-quark case, power corrections are smaller for the pseudorapidity difference between the Higgs boson and the heavy quark than for the corresponding rapidity difference.

\begin{figure}[t!]
\begin{center}
\hspace*{-1ex}\includegraphics[width=0.45\textwidth, page=1]{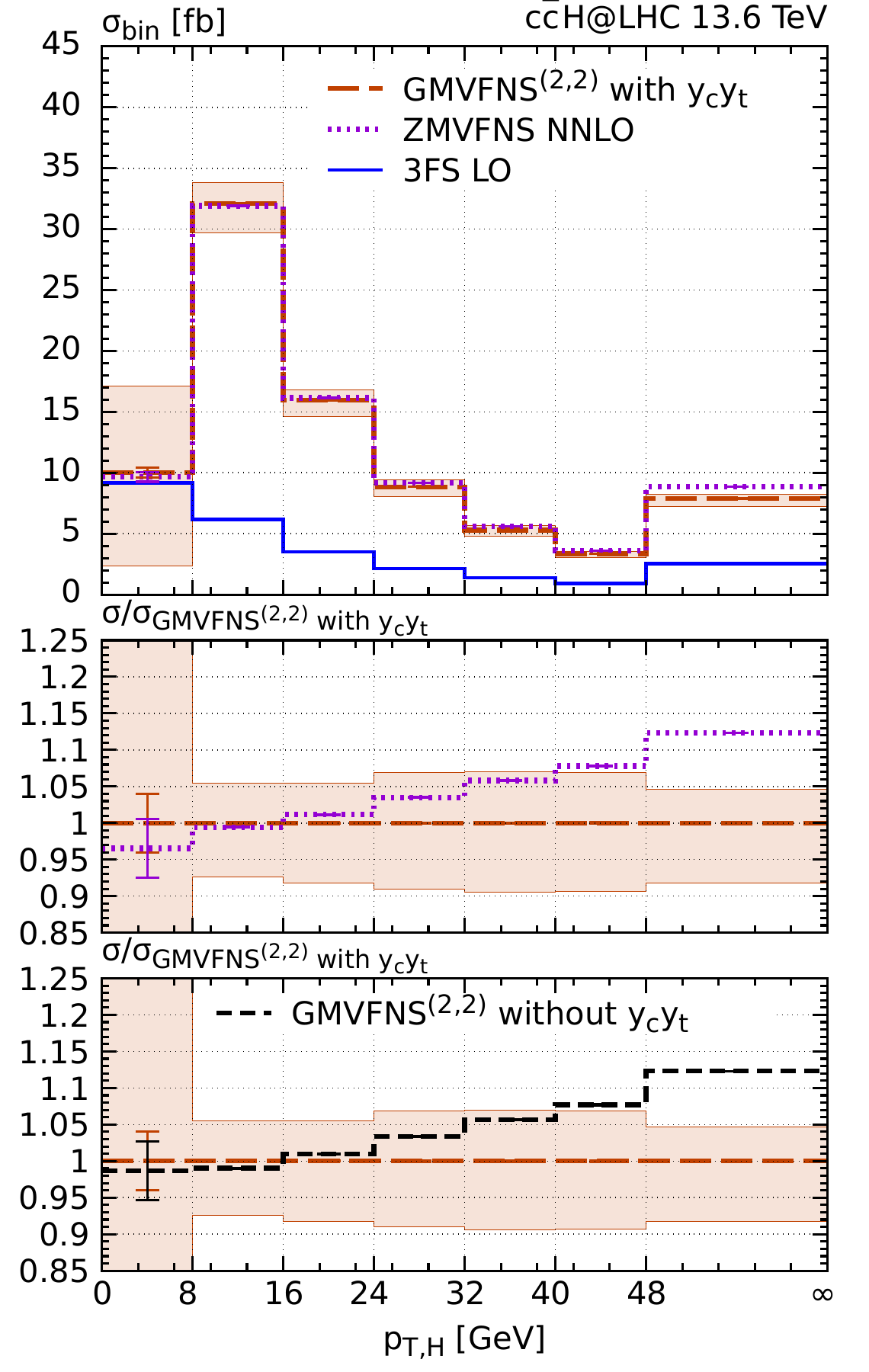}\hspace*{-1ex}\includegraphics[width=0.45\textwidth, page=2]{plots/gmvfns-cch.pdf}\hspace*{-1ex}\vspace*{1ex}
\caption{The figure shows our best GMVFNS prediction (long-dashed, red) for differential Higgs-boson observables, as defined in~\cref{eq:GMVFNSycyt}. The massless prediction at NNLO (dotted, purple) is supplemented by $\mathcal{O}(\alpha_s^2)$ power corrections and the interference term $\mathcal{O}(\alpha_s^3 y_cy_t)$. The upper ratio panel shows the comparison between the ZMVFNS and GMVFNS cross sections, while the lower ratio panel shows the impact of the interference term on the final prediction.}
\label{fig:cchGMVFNS}
\end{center}
\end{figure}

We conclude this section by discussing the GMVFNS predictions for the transverse momentum and rapidity of the Higgs boson. In~\cref{fig:cchGMVFNS}, we show the corresponding cross sections integrated over each kinematic bin, comparing the massless NNLO prediction (dotted, purple) with the GMVFNS$^{(2,2)+y_cy_t}$ result (long-dashed, red), which includes the power corrections at $\mathcal{O}(\alpha_s^2 y_c^2)$ and $\mathcal{O}(\alpha_s^3 y_c y_t)$. To highlight the numerical impact of the interference contribution, we also show the GMVFNS prediction without the $\mathcal{O}(\alpha_s^3 y_c y_t)$ power corrections (dashed, black). As observed for the inclusive cross section, the $y_c^2$ power corrections are numerically small compared to the interference contribution. The latter becomes increasingly important at large transverse momenta, reaching more than $-10\%$ of the full massless $y_c^2$ prediction for $\ptH>48$ GeV. This makes the boosted region particularly sensitive to the sign of the charm Yukawa coupling through the enhanced interference contribution. A sizeable effect is also observed in the Higgs-boson rapidity distribution: in the central region, the GMVFNS prediction differs from the massless result by up to about $-3\%$, with the correction driven by the interference contribution. At small transverse momenta, the same comments already made for $b\bar b H$ production apply: The massless scheme requires $\pt$ resummation and the massive result is crucial, however the relevance is shifted to lower $\pt$ values due to the small charm mass. Indeed, the first bin here is rather wide so that the $\pt\to 0$ divergence is not directly apparent, but can be inferred from the fact that the first bin is much below the second one.
 
\section{Conclusions}\label{sec:conclusions}
We have presented a method to isolate the power corrections associated with the heavy-quark mass in Higgs-boson production in association with a heavy-quark pair, in a fully differential numerical framework. The power corrections are extracted at \(\mathcal{O}(\alpha_s^2)\) and \(\mathcal{O}(\alpha_s^3)\) from the massive LO and NLO predictions, respectively. The isolation is achieved by subtracting from the massive cross section its quasi-collinear logarithms, constructed from the massive OMEs and the massless partonic cross sections, together with a mass-independent constant. The latter is determined through an involved fit to the small-mass limit, and we have established its validity numerically at both inclusive and differential levels at \(\mathcal{O}(\alpha_s^2)\), through a comparison with a direct massless calculation at NNLO in the $gg$-induced channel. The fitting procedure is then extended to \(\mathcal{O}(\alpha_s^3)\) to extract the constant at fully differential level, with the fully inclusive result benchmarked against \texttt{n3loxs}~\cite{Baglio:2022wzu}. The agreement with \texttt{n3loxs} and the stability of the extracted constant provides a strong validation of the logarithmic subtraction procedure. Having identified the overlap between the massive and massless predictions, we have isolated the genuine power corrections in the heavy-quark mass and added this additional contribution to the massless differential prediction, defining a GMVFNS for associated Higgs-boson production with a heavy quark pair. The massless differential predictions up to NNLO accuracy are obtained using a new implementation of the \(q_T\)-slicing method based on a reformulation in the \minnlo{} notation that we have introduced here.

For $b\bar{b}H$ production, power corrections evaluated at the physical bottom-quark mass are positive at the inclusive level, amounting to approximately $+1.2\%$ of the massless N$^3$LO cross section. We also compare the fully integrated results with previous FONLL implementations~\cite{Forte:2016sja,Duhr:2020kzd}: after correcting minor issues in the publicly available
results, we find agreement, which provides further validation of our construction.
The sign of power corrections changes upon imposing a selection cut on the Higgs transverse momentum, becoming negative in the corresponding fiducial regions, with their magnitude decreasing at higher transverse-momentum cuts.
 In the Higgs rapidity distribution, the power corrections exhibit a largely flat behaviour. When a $b$-jet is identified, power corrections are predominantly negative and small in magnitude, except for the rapidity difference and the rapidity--angular separation between the Higgs boson and the leading flavoured jet. We also show that the $y_b y_t$ interference with the top-loop-induced amplitude, which first appears at NLO in the massive calculation, has a bigger and negative impact compared to the genuine $y_b^2$ power corrections. We therefore expect the $\mathcal{O}(\alpha_s^4 y_b y_t)$ interference terms, currently known in the heavy-top limit \cite{Deutschmann:2018avk}, to be more important than the $\mathcal{O}(\alpha_s^4 y_b^2)$ power corrections. Those $\mathcal{O}(\alpha_s^4 y_b y_t)$ corrections are relevant for percent-level accuracy on the $b\bar bH$ cross section.
 
In the case of $c\bar{c}H$ production, power corrections evaluated at the physical charm-quark mass exhibit differential shape effects similar to those observed in the $b\bar{b}H$ process. However, their numerical impact is approximately one order of magnitude smaller than in bottom-quark case. Owing to their small numerical impact, the massless scheme for the $y_c^2$ contribution already provides an excellent approximation for observables inclusive over radiation and in high-energy regions. However, we stress the importance of power corrections from interference contributions of order $\mathcal{O}(\alpha_s^3 y_c y_t)$. These are enhanced by the top-quark Yukawa coupling, and their importance relative to the $y_c^2$ prediction grows in the boosted-Higgs region.

The power corrections isolated in this work constitute gauge-invariant contributions to Higgs-boson production in association with heavy quarks. Their clear separation allows for a flexible combination with the massless state-of-the-art cross sections for $b\bar{b}H$ and $c\bar{c}H$ production. The same decomposition can be applied to $t\bar{t}H$ production, enabling a systematic assessment of power corrections at the differential level, which we identify as an interesting direction for future work. Beyond fixed order, a natural outlook is the inclusion of the power corrections in the existing calculations matched with parton shower for $b\bar{b}H$ production, providing realistic, fully exclusive predictions that consistently account for finite-mass effects. Finally, the method, first introduced for Drell-Yan production at moderate and low dilepton masses~\cite{Gauld:2021zmq} and further developed here for $Q\bar{Q}H$ production, could be extended to other scattering processes involving heavy quarks in the hard scattering, improving the description of quark mass effects in other phenomenologically relevant signals.\\

\noindent {\bf Acknowledgements.}
We thank Marco Guzzi, Pavel Nadolsky and Keping Xie for fruitful discussions as well as collaboration on related work. We are indebted to Arnd Behring for his help with the use of the \texttt{libome} library for cross-checks. We are grateful to Claude Duhr, Stefano Forte, Valentin Hirschi, Bernhard Mistlberger, Davide Napolitano and Maria Ubiali for helpful discussions on comparisons of the total cross section. We have used the Max Planck
Computing and Data Facility (MPCDF) in Garching and the ETH central high-performance computing (HPC) cluster in Lugano to carry out the calculations presented
here. C.B. acknowledges funding from the
Swiss National Science Foundation, grant 10010632.
 In the final phase of this work M.W.\ was supported in part by ERC grant UPGREAT-LHC (Grant Agreement No.\ 101231652). 

\appendix
\crefalias{section}{appendix}

\section{\minnlo{}-inspired $q_T$-slicing formulation}
\label{app:qtslicing}

In this section, we provide some details on the formulation of a fixed-order $q_T$-slicing representation of NNLO QCD corrections for the production of a colour-singlet system $\rm X$ using the \minnlo{} formalism. Introducing a transverse-momentum cutoff defined by $\pt=r_{\rm cut}M$, where $M$ is the invariant mass of the colour-singlet state and $r=\pt/M$, we decompose the fully differential NNLO cross section at the scale $\mu=\mu_{\rm FO}$ as
\begin{align}
\D\sigma^{\rm NNLO}_{\rm X}\Big|_{\mu_{\rm FO}}
=
\D\sigma^{\rm NNLO}_{\rm X}\Big|_{\mu_{\rm FO},\, r<r_{\rm cut}}
+
\D\sigma^{\rm NNLO}_{\rm X}\Big|_{\mu_{\rm FO},\, r>r_{\rm cut}}\,.
\label{eq:app:pt_split}
\end{align}
The second term on the right-hand side is the above-cut contribution, and corresponds to the NLO calculation for XJ production. The first contribution is the below-cut contribution, which is given by the integral of the differential cross section from $0$ to $M r_{\rm cut}$. Replacing the integral by the singular contribution while dropping power corrections in $r_{\rm cut}$, we have 
\begin{align}\label{eq:app:below}
\D\sigma^{\rm NNLO}_{\rm X}\Big|_{\mu_{\rm FO},\, r<r_{\rm cut}} &=\left[\int_0^{M r_{\rm cut}} \D \pt\,\frac{\D \sigma^{\rm res}}{\D \pt}\right]_{\mathcal{O}(\alpha_s^2),\mu_{\rm FO}}+\mathcal{O}(r_{\rm cut}^n)\\
&= \label{eq:diffNNLO}
\left[\int_0^{\pt^{\max}} \D \pt\,\frac{\D \sigma^{\rm res}}{\D \pt}\right]_{\mathcal{O}(\alpha_s^2),\mu_{\rm FO}}
-
\int_{ M r_{\rm cut} }^{\pt^{\max} } \D \pt\,
\left[\frac{\D\sigma^{\rm res}}{\D \pt}\right]_{\order{\as^2},\,\mu_{\rm FO}}+\mathcal{O}(r_{\rm cut}^n) \,,
\end{align}
where $\pt^{\max}$ is the kinematical bound of the transverse-momentum integral and the leading power $n>0$ depends on the observable and the phase-space cuts, with possible logarithmic enhancements. Note that in the second term of the lower line we have exchanged the integration and perturbative expansion, which is valid since the $p_T=0$ boundary is not included in that integral. We stress that after the approximation the right-hand side is only differential in the Born phase space $\Phi_{\rm B}$.
The resummed spectrum (differential in $\Phi_{\rm B}$ and $\pt$) is written as
\begin{equation}
\frac{\D\sigma^{\rm res}}{\D \pt}
=
\frac{\D}{\D \pt}
\Bigl(
e^{-\tilde S(\pt)}\,\mathcal L(\pt)
\Bigr)
=
e^{-\tilde S(\pt)}\,D(\pt)\,,
\label{eq:app:res}
\end{equation}
with
\begin{equation}
D(\pt)
=
\mathcal L'(\pt)
-
\tilde S'(\pt)\,\mathcal L(\pt)\,,
\label{eq:app:Ddef}
\end{equation}
where the prime denotes the derivative with respect to $\pt$. The PDFs and the powers of the strong coupling beyond the Born powers are evaluated at the scale $\mu(\pt)=\mu_{\rm FO}\,\exp(-\tilde L(\pt))$, while all Born coupling powers (for $b\bar{b}\to H$ in particular the ones of the Yukawa coupling) are evaluated at the hard scale $\mu_{\rm FO}$.
The luminosity factor $\mathcal L$, the Sudakov radiator $\tilde S$ and the function $D$, expanded in the strong coupling constant as
\begin{align}
    X(\pt)=\sum_i \left(\frac{\as(\mu(\pt))}{2\pi}\right)^i X^{(i)}(\pt;\mu(\pt))\,,\qquad X\in\{\mathcal L,\tilde S,D\}\,
\end{align}
are reported in \citeres{Monni:2019whf,Monni:2020nks}, with the explicit scale dependence of the coefficients understood as therein and 
the additional scale dependence due to the Yukawa coupling
as defined in~\citere{Biello:2024vdh}. The fully integrated contribution is directly obtained from the total derivative and, for $\tilde L(\pt^{\max})=0$, yields the boundary term $\mathcal{L}(\mu_{\rm FO})$ given in the main text right after \cref{eq:qtres}.
Expanding the resummed result at $\order{\as^2}$ and at a generic scale $\mu$, we have
\begin{align}
\label{eq:app:Dfixed}
\Big[e^{-\tilde S}D\Big]_{\order{\as^2},\,\mu}&=\frac{\as(\mu)}{2\pi}\,D^{(1)}(\pt;\mu)+\left(\frac{\as(\mu)}{2\pi}\right)^2\Big[D^{(2)}(\pt;\mu)-\tilde S^{(1)}(\pt;\mu)\,D^{(1)}(\pt;\mu)\Big]\,,
\end{align}
with the perturbative coefficients of the $D$ terms at the scale $\mu$ that are related to the ones at the transverse-momentum dependent scale $\mu(\pt)$, $D^{(i)}(\pt)\equiv D^{(i)}(\pt;\mu(\pt))$, via~\cite{Biello:2024vdh}
\begin{align}
    D^{(1)}(\pt;\mu)&=D^{(1)}(\pt)\Big|_{\text{coupl+PDF}(\mu)}\,,\nonumber\\
D^{(2)}(\pt;\mu)&=D^{(2)}(\pt)\Big|_{\text{coupl+PDF}(\mu)}
+\ln\frac{\mu^2(\pt)}{\mu^2}\,\big(P^{(0)}\otimes D^{(1)}\big)_{\rm sym} \nonumber \\
&\qquad
-2\pi\beta^{(0)}\ln\frac{\mu^2(\pt)}{\mu^2}\,D^{(1)}(\pt)\Big|_{\text{coupl+PDF}(\mu)}\,.
\end{align}
Here, the subscript $\text{coupl+PDF}(\mu)$ indicates that the strong coupling beyond the Born powers and the PDFs are evaluated at the fixed input scale $\mu$, leaving the explicit scale dependence of the coefficients unchanged, while $(P^{(0)}\otimes D^{(1)})_{\rm sym}$ denotes the sum of the convolutions of the splitting functions with the PDFs of each incoming leg. We refer to~\citere{Biello:2024vdh} for details with the explicit expressions. For compactness, we keep the distinction between renormalisation and factorisation scales implicit.  In the equation above, $\beta^{(0)}=(11C_A-4T_Rn_f)/(12\pi)$ is the leading coefficient of the QCD beta function.

We consider the following possible prescriptions for the logarithm:
\begin{align}\label{eq:modlogs}
\tilde L(p_T) =
\begin{cases}
\displaystyle \frac{1}{p}\ln\left[1+\left(\frac{M}{p_T}\right)^p\right]\,,\\[6pt]
\displaystyle \ln\left(\frac{M}{p_T}\right)\Theta(M-p_T)\,.
\end{cases}
\end{align}
We stress that any definition of logarithms that has the right singular behaviour is valid for the slicing. However, for logarithms that do not vanish at the kinematical upper bound, including the first choice for finite $p$, there will be additional boundary terms that cancel exactly between the two integrals in~\cref{eq:diffNNLO}. Note that the second choice in the above equation is the functional limit of the first choice for $p\rightarrow\infty$ and is exactly equivalent in the final slicing formula to the canonical logarithm without theta function used in the numerical results of this manuscript. We therefore introduce the corresponding Jacobian $J(\pt)=-\pt\,\D\tilde L(\pt)/\D\pt=(M/\pt)^p/(1+(M/\pt)^p)$. As a result, every term in~\cref{eq:app:Dfixed} is of the form $\tilde L^n(\pt) J(\pt)/\pt$ with $n\geq 0$. For $\tilde L(\pt^{\max})=0$, the integral reads
\begin{align}
    \int_{M r_{\rm cut}}^{\pt^{\max}} \D \pt \frac{J(\pt)}{\pt} \tilde L^n(\pt)=\frac{\tilde L^{n+1}(M r_{\rm cut})}{n+1}
\end{align}
and the non-local subtraction counterterm reads
\begin{align}\label{eq:intDFO}
    &\int_{ M r_{\rm cut} }^{ \pt^{\max} } \D \pt\,
\left[\frac{\D\sigma^{\rm res}}{\D \pt}\right]_{\order{\as^2},\,\mu_{\rm FO}}
\nonumber \\
&=\Big[\frac{\as(\mu_{\rm FO})}{2\pi} D^{(1)}(\pt;\mu_{\rm FO})\Big(1-\frac{\as(\mu_{\rm FO})}{2\pi}\tilde S^{(1)}(\pt;\mu_{\rm FO})\Big) \nonumber\\
&\qquad+\left(\frac{\as(\mu_{\rm FO})}{2\pi}\right)^2D^{(2)}(\pt;\mu_{\rm FO})\Big]_{\tilde L^n J/\pt\,\to\,\tilde L^{n+1}(Mr_{\rm cut})/(n+1)}\,,
\end{align}
which concludes the derivation of the slicing formula in~\cref{eq:qtslicing}, where we kept the strong couplings implicit in the coefficients for compactness.

The $q_T$-subtraction method~\cite{Catani:2007vq}
organises the same singular terms in a counterterm whose
small-$\pt$ limit reads
\begin{equation}
\label{eq:app:Sigma}
\frac{\D\sigma^{\rm CT}}{\D\pt^2}
\underset{\pt\to0}{\simeq}
\frac{1}{\pt^2}\sum_{n=1}^2\Big(\frac{\as}{\pi}\Big)^n
\sum_{k=1}^{2n}c^{(n;k)}
\ln^{k-1}\frac{M^2}{\pt^2}
\;\otimes\;\D\sigma^{(0)}\,,
\end{equation}
where $\D\sigma^{(0)}$ denotes the Born cross section and
the coefficients $c^{(n;k)}$ are determined by the resummation
coefficients in impact-parameter space~\cite{Bozzi:2005wk}.
We have verified the analytic correspondence between the
singular terms of the two counterterms.
The integrated counterterm in the conventional $q_T$-subtraction
formulation (used e.g.\ in the {\sc Matrix} framework~\cite{Grazzini:2017mhc}),
expressed in terms of the functions $\tilde I_n$
of~\citere{Bozzi:2005wk}, differs from ours, up to power
corrections in $r_{\rm cut}$, by an additional
constant $\Delta_{\zeta_3}=4\zeta_3(\as/\pi)^2
\Sigma^{(2;3)}\otimes\D\sigma^{(0)}$ originating from the
Bessel transformation, where $\Sigma^{(2;3)}$ is defined
as in~\citere{Bozzi:2005wk}.
This difference is compensated by a corresponding shift
in the hard-collinear contribution,
$\mathcal H\otimes\D\sigma^{(0)}
=\mathcal L(\mu_{\rm FO})+\Delta_{\zeta_3}$,
which is accounted for by the \minnlo{} redefinitions of the
two-loop hard and collinear coefficient functions
\cite{Monni:2019whf}.
The two formulations are therefore equivalent, with the
different choice of counterterm (and modified logarithm)
introducing only power corrections in $r_{\rm cut}$.
 
\section{Comparison to previous results for the total cross section}
\label{app:Inclusive}

The inclusive cross section for $b\bar{b}H$ production has previously been obtained in GMVFNS implementations within the
FONLL~\cite{Forte:2015hba,Forte:2016sja,Duhr:2020kzd} as well as the NLO+NNLL$_{\rm part}$+$y_b y_t$~\cite{Bonvini:2015pxa,Bonvini:2016fgf}
frameworks.
The GMVFNS construction defined in Eq.~\eqref{eq:GMVFNS} is most closely related to the FONLL construction.
Schematically, the FONLL cross section takes the form
\begin{equation} \label{eq:FONLL}
\sigma^{\rm FONLL} = \sigma^{(4)} + \sigma^{(5)} - \sigma_{\rm overlap}\,,
\end{equation}
where the 4FS and 5FS predictions are added, and an overlap term is introduced to remove the double counting between the two.
In the language of~\cref{sec:method}, the overlap is the massless limit of the 4FS prediction,
\begin{equation}
\sigma_{\rm overlap} = \sigma_{L}(m_Q) \;+\; \sigma_{0} \,,
\end{equation}
where $\sigma_0$ is the massless calculation without heavy-quark initial states (not the full 5FS prediction $\sigma^{(5)}$), and
typically all contributions are expressed in terms of 5FS PDF and $\alpha_s$ inputs.
When all contributions on the right-hand side of Eq.~\eqref{eq:FONLL} are evaluated at fixed order with inputs defined in a consistent
scheme (e.g.\ with 5FS PDFs and $\alpha_s$), the construction is equivalent to that of Eq.~\eqref{eq:GMVFNS} (see also the discussion
in~\citere{Chaubey:2025lan}).

\begin{figure}[t!]
\begin{center}
\hspace*{-1ex}\includegraphics[width=0.7\textwidth]{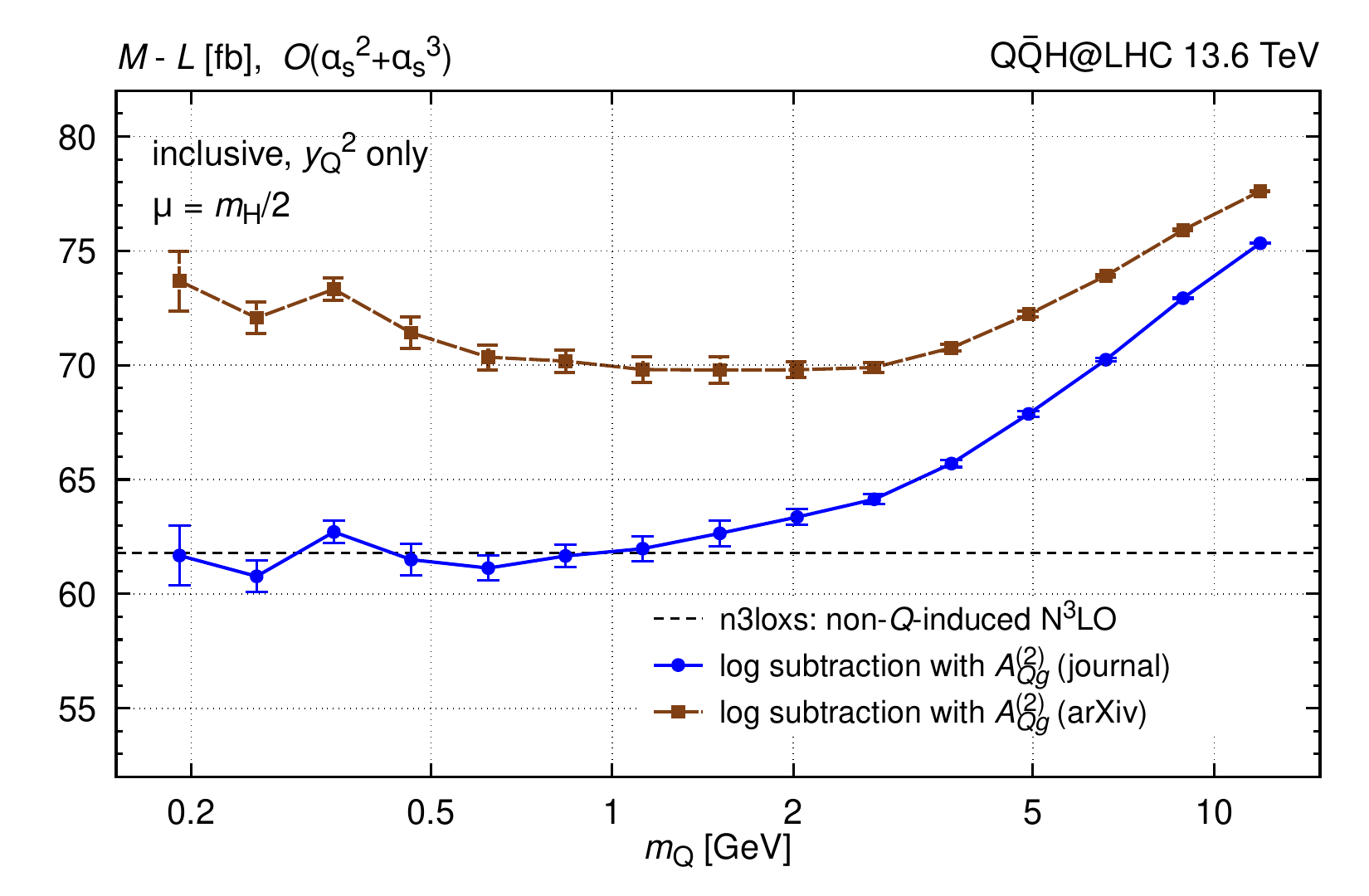}
\vspace*{1ex}
\caption{Small-mass scan of the difference between the massive prediction and the logarithmic subtraction with the typo of~\citere{Buza:1996wv} (arXiv version, brown) and with the
typo corrected (journal version, blue). The difference is compared with the
constant extracted from the massless N$^3$LO code of~\citeres{Duhr:2019kwi,Baglio:2022wzu}.}
\label{fig:MmLsubtractions}
\end{center}
\end{figure}

This is the case for the so-called ``FONLL-C'' predictions presented in~\citere{Duhr:2020kzd}, and we can therefore compare our power
corrections to their results through the relation
\begin{equation} \label{eq:FONLL_PC}
\sigma^{\rm FONLL} - \sigma^{(5)} = \sigma^{(4)} - \sigma_{\rm overlap} \equiv \sigma_{\rm PC}\,.
\end{equation}
At first we did not find agreement with the numerical results of~\citere{Duhr:2020kzd}: there, the power corrections were found to
increase the 5FS prediction by $\approx 2\%$, while we find an increase of $\approx 1.2\%$.
The origin of this difference has been traced to the two-loop OME $A_{Qg}^{(2)}(z,\mu_F^2/m_b^2)$.
The ancillary files published alongside~\citere{Duhr:2020kzd} contain the $m_b$-independent constant term of $A_{Qg}^{(2)}$ in the form given in~\citere{Buza:1996wv}, the arXiv version of which contains a typographical error: the $C_A T_R$ term proportional to
$\big[{\rm Li}_2(-z) + \ln z \ln(1+z)\big]$ has the coefficient $(16 + 16z^2)$ instead of $(16z + 16z^2)$.\footnote{We are grateful to Keping Xie for first pointing out this typographical error.} This typographical error is corrected in the journal version of~\citere{Buza:1996wv}.
As can be seen from Eq.~\eqref{eq:L3}, this constant enters $\sigma_L^{(3)}$ in two places: through
$f_g\otimes A^{(2)}_{Qg}\otimes \D\hat\sigma^{(1)}_{Qg}\otimes f_g$, where it gives a mass-independent constant, and through
$f_g\otimes A^{(2)}_{Qg}\otimes \D\hat\sigma^{(0)}_{Q\bar Q}\otimes A^{(1)}_{Qg}\otimes f_g$, where it multiplies a single power of
$\ln(\mu_F^2/m_b^2)$.
Consequently, the typo in~\citere{Buza:1996wv} introduces a constant shift and
also spoils the cancellation of the mass logarithms against the 4FS calculation,
as can be seen from the small-mass limit shown in~\cref{fig:MmLsubtractions} with our numerical setup.
Once the typo is corrected, we find agreement with the FONLL-C construction
of~\citere{Duhr:2020kzd}. Indeed, with the corrected constant and at the physical bottom-quark mass, we find a smaller power correction, $\sigma^{(4)} - \sigma_{\rm overlap} = 6.07(12)\,\text{fb}$, compared with $10.4\,\text{fb}$ obtained with the typographical error in the OME constant, and in good agreement with our prediction in~\cref{tab:bbhxsec}.

\begin{figure}[t!]
\begin{center}
\hspace*{-1ex}\includegraphics[width=0.7\textwidth]{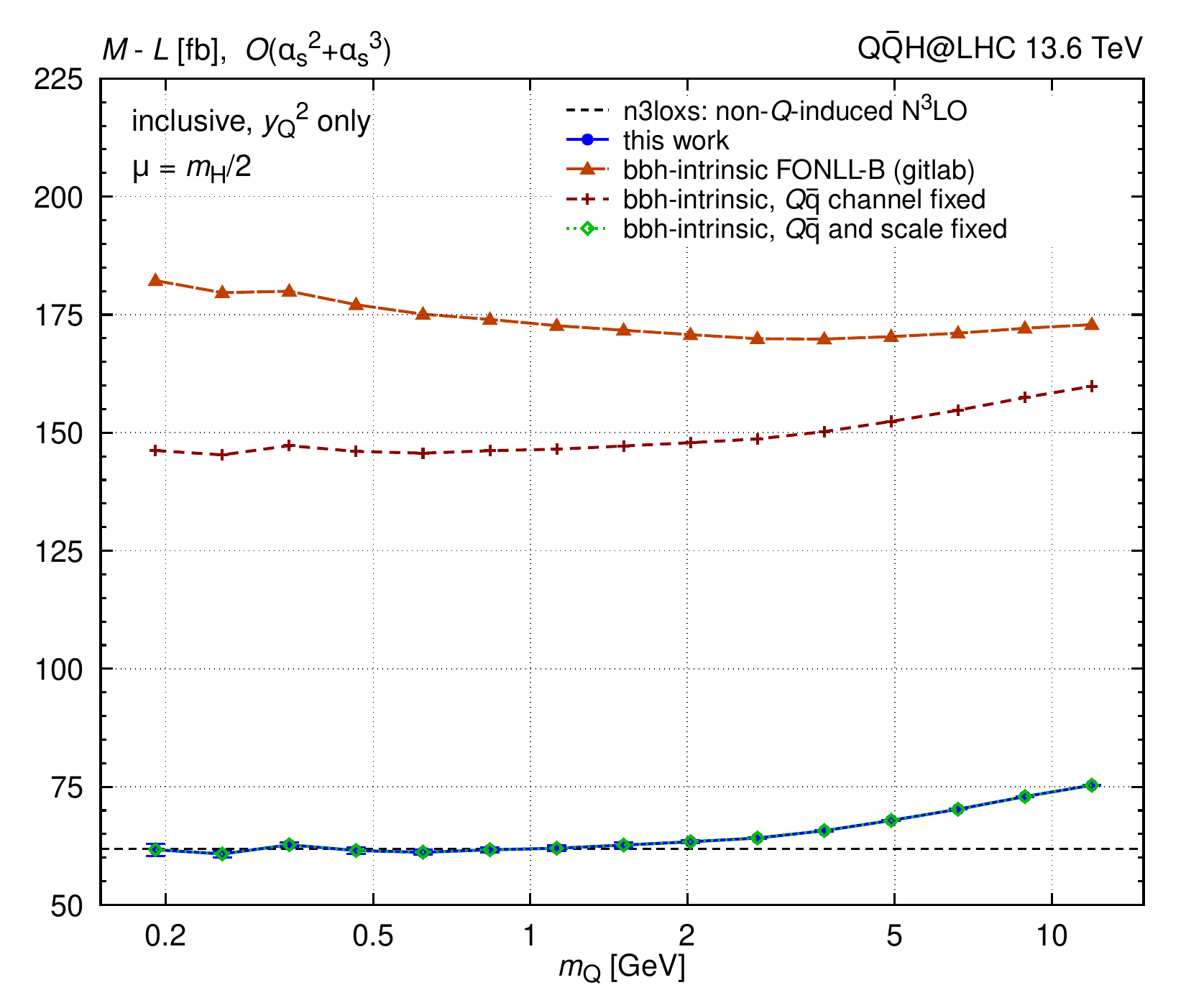}
\vspace*{1ex}
\caption{Small-mass scan of the difference between the massive prediction and the logarithmic subtraction of this work and the subtraction of {\tt bbH-intrinsic} used for FONLL-B predictions with the setup of this manuscript. The different lines show the small-mass behaviour after the small fixes, with the correct green line in agreement with our results.}
\label{fig:MmLbbhfonll}
\end{center}
\end{figure}

The construction of the ``FONLL-B'' prediction of~\citere{Forte:2016sja} does not allow for a simple comparison at the level of the power
corrections as above.
However, the logarithmic subtraction terms contained in its $\sigma_{\rm overlap}$ are constructed in the same way as in the ``FONLL-C''
prediction, with the exception of the pure $\mathcal{O}(\alpha_s^3)$ constants, and correspond to the inclusive version of the logarithmic
cross section of Eq.~\eqref{eq:L3}.
We have compared them numerically with the latest public program {\tt bbH-intrinsic FONLL}.\footnote{We thank the authors of~\citere{Forte:2016sja} for
pointing us to the updated version of the FONLL-B code at
\url{https://gitlab.com/dnapoletano/bbh-intrinsic-public}.}
We find agreement for all of the individual ingredients (the OMEs, including the corrected constant of $A_{Qg}^{(2)}$, and the inclusive
coefficient functions), but we found a difference in the assembled overlap.
This was traced to the term $f_g\otimes A^{(1)}_{Qg} \otimes \D\hat{\sigma}^{(2)}_{Qq} \otimes f_{\Sigma}$, which in the
public code is evaluated with the $q\bar q$ coefficient function instead of the $Qq$ one.
Another small discrepancy, relevant only when the matching scale differs
from the Higgs-boson mass, is related to the $\mathcal{O}(\alpha_s^3)$ counterterm of Eq.~(12) of Ref.~\cite{Forte:2016sja}, which is evaluated with the scale fixed to $m_H$, instead of the general matching scale. We noticed the mismatch in our comparison, since our setup uses $m_H/2$ for the scale. In~\cref{fig:MmLbbhfonll}, we show the small-mass limit using the logarithmic subtraction of the public {\tt bbH-intrinsic} program and its agreement with our results and with the massless N$^3$LO constant after implementing the changes described above.

\providecommand{\href}[2]{#2}\begingroup\raggedright\endgroup

\end{document}